\documentclass[10pt,letterpaper]{article}
\usepackage[top=0.85in,left=2.75in,footskip=0.75in]{geometry}

\usepackage{amsmath,amssymb}

\usepackage{changepage}

\usepackage{textcomp,marvosym}

\usepackage{cite}

\usepackage{nameref,hyperref}

\usepackage[right]{lineno}

\usepackage[nopatch=eqnum]{microtype}
\DisableLigatures[f]{encoding = *, family = * }

\usepackage[table]{xcolor}

\usepackage{array}

\usepackage{tabularx}
\usepackage{booktabs}
\usepackage{enumitem}

\newcolumntype{+}{!{\vrule width 2pt}}

\newlength\savedwidth

\raggedright
\usepackage[aboveskip=1pt,labelfont=bf,labelsep=period,justification=raggedright,singlelinecheck=off]{caption}

\makeatletter
\renewcommand{\@biblabel}[1]{\quad#1.}
\makeatother

\usepackage{lastpage,fancyhdr,graphicx}
\usepackage{epstopdf}
\fancyheadoffset[L]{2.25in}
\fancyfootoffset[L]{2.25in}

\begin{document}
\vspace*{0.2in}

\begin{flushleft}
{\Large
\textbf{Comparing approaches to screening for cognitive impairment during sleep studies in the George B. Moody PhysioNet Challenge 2026} 
}
\newline
\\
Xavier~A~Velez\textsuperscript{1},
Audrey~Weigle\textsuperscript{2},
Qichen~Li\textsuperscript{2},
Zuzana~Koscova\textsuperscript{2},
Haoqi~Sun\textsuperscript{3,4},
Shenghan~Wen\textsuperscript{2,5},
Umakanth~Katwa\textsuperscript{4,6},
Robert~Thomas\textsuperscript{3,4},
Dennis~Hwang\textsuperscript{7},
Lynn~M~Trotti\textsuperscript{8},
Emmanuel~Mignot\textsuperscript{9},
Reza~Sameni\textsuperscript{2,10},
Samaneh~Nasiri\textsuperscript{2},
M~Brandon~Westover\textsuperscript{9},
Yashar~Kiarashi\textsuperscript{2},
Matthew~A~Reyna\textsuperscript{2*},
Gari~D~Clifford\textsuperscript{2,10,11,12*}
\\\bigskip
\textsuperscript{1}\,Department of Electrical and Computer Engineering, Georgia Institute of Technology, Atlanta, Georgia, USA \\
\textsuperscript{2}\,Department of Biomedical Informatics, Emory University, Atlanta, Georgia, USA \\
\textsuperscript{3}\,Department of Neurology, Beth Israel Deaconess Medical Center, Boston, MA, USA \\
\textsuperscript{4}\,Harvard Medical School, Boston, MA, USA \\
\textsuperscript{5}\,Department of Biomedical Engineering, Tsinghua University, Beijing, China \\
\textsuperscript{6}\,Boston Children's Hospital, Boston, MA, USA \\
\textsuperscript{7}\,Kaiser Permanente, San Bernardino County Sleep Disorders Center, San Bernardino, CA, USA \\
\textsuperscript{8}\,Department of Neurology and Emory Sleep Center, Emory School of Medicine, Atlanta, GA, USA \\
\textsuperscript{9}\,Department of Neurology, Stanford University, Palo Alto, CA, USA \\
\textsuperscript{10}\,Department of Biomedical Engineering, Emory University and the Georgia Institute of Technology, Atlanta, Georgia, USA \\
\textsuperscript{11}\,Department of Biomedical Engineering, Johns Hopkins University, Baltimore, Maryland, USA \\
\textsuperscript{12}\,Department of Anesthesiology and Critical Care Medicine, Johns Hopkins University, Baltimore, Maryland, USA \\
\textsuperscript{*}\,co-senior authors
\\
\bigskip

$\dagger$ gari@dbmi.emory.edu

\end{flushleft}


%
\section*{Abstract}

Sleep has multiple functions critical for brain and general health.  Sleep disturbances are associated with early stages of neurodegeneration. Polysomnograms (PSG) measure the output of several sleep sub-systems, including electrocortical, motor, autonomic and respiratory. The George B. Moody PhysioNet Challenge 2026 asked teams to predict a diagnosis of mild cognitive impairment, Alzheimer’s disease, or dementia one to six years after a clinical PSG, scored by an age-conditioned area under the receiver operating characteristic curve (AC-AUROC) on data from a held-out institution. With identical data, metrics, and test sets across teams, the Challenge offers a natural experiment for identifying which design choices are associated with performance. 41 Challenge submissions were traced from their training and inference code with large language model assistance and manual verification. A 26-item binary rubric was built to encode decisions covering model architecture, training objectives, signal inputs, annotation inputs, and demographics. We also grouped teams into a five-class architectural taxonomy and built a profile of 700 library calls. The taxonomy showed that teams fusing classical machine learning with custom neural networks, without pretrained foundation models, performed best (mean $0.70$ vs. $0.61\text{--}0.65$; false discovery rate (FDR)-adjusted $q = 0.018$). Custom representation learning showed the strongest positive association (FDR-adjusted $q = 0.002$), whereas frozen foundation models showed no detectable association. We speculate that foundation models did not significantly affect performance due to their non-task-specific nature. Electrooculography input was negatively associated with performance, potentially reflecting broad multi-modal input without implementation of an integration strategy. Fusion modeling combined with ECG or EMG input was also positively associated. Library-call similarity tracked performance similarity (Mantel $r = 0.20$; $p = 0.002$). The best submissions reached an AC-AUROC below $0.75$, indicating that single-night PSG carries age-independent information associated with future cognitive impairment but may not yet be sufficient for useful screening.


%
\section*{Author summary}

Cognitive impairment due to neurodegenerative disease is linked to sleep disturbances, and hospitals collect large quantities of sleep data every night. The 2026 George B. Moody PhysioNet Challenge asks whether a single night of sleep recordings can reveal signs of cognitive impairment years before diagnosis. Because age is a major factor in cognitive decline, models can appear accurate simply by learning to estimate a patient's age. To address this, teams were evaluated on how well they distinguished between patients of similar ages. This meta-analysis included 41 participating teams, all of which used the same dataset and were tested on recordings from the same unseen hospital, allowing direct comparison of their approaches. The top-performing teams incorporated custom representation learning into their training, while combining traditional machine learning with neural networks was also associated with better performance. Large pretrained ``foundation'' models offered no clear advantage. Even the top-performing models fell short of the accuracy needed for practical screening. These findings suggest that overnight sleep recordings contain signals of future cognitive decline, but a single night may not be enough to reliably identify those at risk.

\clearpage
\newgeometry{top=0.85in,left=1in,right=1in,footskip=0.75in}

\section*{Introduction}

The George B. Moody PhysioNet Challenge 2026 invited participants to compete in a cognitive impairment prediction task using single-night polysomnography (PSG) \cite{2026Challenge, Goldberger2000}. Cognitive impairment in this work is defined as a set of mild cognitive impairment (MCI), Alzheimer's Disease (AD), or dementia (all types), in which any of these diagnoses would result in a binary cognitive impairment label. Challenge participants were tasked with designing a model that predicts a cognitive impairment diagnosis between one and six years after the PSG recording using any combination of electroencephalography (EEG), electrocardiography (ECG), electromyography (EMG), electrooculography (EOG), respiratory effort sensors, and thermal or pressure-based airflow sensors. In addition to the raw sensor data, sleep stages and clinical event markers (arousals, respiratory events, and limb movements) generated by the Complete Artificial Intelligence Sleep Report (CAISR) system \cite{nasiri-2025} were pre-computed and made available for use. We refer to the original Challenge paper \cite{2026Challenge} for a complete description of the Challenge.

Predicting cognitive impairment from PSG is a particularly salient task, given the well-established and documented links between neurodegeneration and disrupted sleep architecture \cite{zhang-2022}. However, published standalone models often run into two distinct problems: 1) age confounding, and 2) analytic flexibility. Sleep EEG markers of aging can be detected across the spectrum of cognition from cognitively normal to MCI to dementia, but age itself holds the strongest known association with cognitive decline \cite{ye-2020}. Changes in sleep macro- (e.g., sleep stages, efficiency) and micro-architecture (e.g., slow waves, spindles) are also highly correlated with aging. This creates implicit age confounding, where clinical models have been documented achieving high conventional area under the receiver operating characteristic curve (AUROC) largely by estimating shortcut variables rather than using age-independent features or signal \cite{degrave-2021}. 

With regard to analytic flexibility, clinical PSG also varies in channels, montages, sampling rates, and scoring practices across institutions. A single team or group publishing a standalone solution needs to choose among raw signals, hand-crafted features, sleep event annotations, demographics, and any number of model architectures and training objectives. This magnitude of decision-making creates the potential for blind spots, where a single team of researchers may report results while being unaware of different training objectives, modalities, or physiologically relevant mechanisms that could have led to better performance or generalization. When many teams analyze the same electrophysiological data, these team-level decisions can change the conclusions. In one study, 70 teams analyzing one fMRI dataset reached contradicting results for the same hypotheses, attributed largely to differences in analysis methodology \cite{botvinik-nezer-2020}. Another study organized a 168-team initiative to measure the same effect of reproducibility using different methodologies with EEG data \cite{trubutschek-2023}.

Challenges address both problems at once, since many teams make different choices under a set of identical data, evaluation metrics, and hidden test sets. Prior works have used this structure to identify effective design choices in drug sensitivity prediction \cite{community-2014}, cancer prognosis \cite{Margolin-2013}, biomedical image analysis \cite{eisenmann-2023}, and ECG lead classification \cite{hong-2022}. To our understanding, this study is the first such analysis for sleep data, prediction of future cognitive impairment diagnoses, and a metric that conditions on age. In this meta-analysis of the George B. Moody PhysioNet Challenge 2026, we ask which model architectures, training objectives, signal inputs, annotation inputs, and demographic variables were associated with higher age-conditioned AUROC (AC-AUROC) on an unseen institution.

\section*{Materials and methods}

\subsection*{Challenge Overview}

The Challenge used PSG, demographic, and diagnostic data from the Human Sleep Project~\cite{li-2023}. The Challenge publicly shared data from three sites as a training set \cite{2026ChallengeKaggleSmall,2026ChallengeKaggleLarge} and privately retained data from two sites as hidden validation and test sets.

The Challenge data included several data types
\begin{itemize}
    \item PSG data with electroencephalography (EEG), electrooculography (EOG), electromyography (EMG), electrocardiography (ECG), chest and abdominal respiratory effort sensor recordings, and thermal or pressure-based airflow sensor signal recordings, as available, for patients completing overnight sleep studies;
    \item Expert human annotations of PSG data, including sleep staging and various events;
    \item Algorithmic annotations of PSG data, including sleep staging and various events, from the Complete AI Sleep Report (CAISR) algorithm \cite{nasiri-2025};
    \item Routinely collected demographic data, including age, sex, race/ethnicity, and body mass index (BMI), as available; and
    \item International Classification of Diseases (ICD) diagnostic codes and diagnosis dates for mild cognitive impairment (MCI), Alzheimer's disease (AD), and dementia as well as for non-cognitive impairment (CI)-related diagnoses, as defined in \cite{2026Challenge}.
\end{itemize}

The Challenge invited teams to develop open-source algorithms for using PSG data, algorithmic annotations, and demographic data from sleep studies to predict future cognitive impairment diagnoses between one to six years after the sleep study. The Challenge evaluated the submitted algorithms using an age-conditioned area under the receiver-operating character curve (AUROC) metric that assesses a model's ability to predict cognitive impairment while conditioning on age, which is highly correlated with cognitive impairment diagnoses, to quantify the contributions of the sleep study to the model's predictions.

A total of 138 teams with over 600 participants submitted a total of 1234 entries during the course of the Challenge, resulting in 92 teams with working code. Participating teams submitted entries during the Challenge, with evaluation of up to 15 entries from each team on the validation set during the Challenge and at most 1 entry from each team on the test set shortly after the Challenge. The original Challenge paper \cite{2026Challenge} describes the Challenge structure and data in more detail.

\subsection*{Rationale for Using Age-Conditioned AUROC}
The risk of cognitive impairment increases substantially with age. Therefore, age alone can provide considerable predictive power for cognitive impairment prognosis. A model that assigns higher risk to older individuals may therefore achieve a high conventional AUROC, even without using any physiological information from the PSG. The primary objective of this Challenge was, however, to determine how much additional predictive information PSG recordings provide beyond what is already known from a patient's age. Specifically, among individuals of the same age, can physiological signals recorded during sleep help distinguish those who will subsequently receive a diagnosis of cognitive impairment from those who will not?

To address this question, we introduced the AC-AUROC, which restricts pairwise comparisons between positive and negative cases to individuals of approximately the same age (within two years). By limiting the contribution of age differences to model discrimination, this metric provides a more informative assessment of the predictive value of PSG recordings beyond age alone.

Formally, the Challenge defined AC-AUROC as
\begin{equation}
\begin{aligned}
s^\delta
    & = {\Pr}(z_i > z_j \:|\: c_i \in {\mathcal P}, \: c_j \in {\mathcal N}, \: |a_i - a_j| \leq \delta) \\
    & \quad\quad + \frac{1}{2} {\Pr}(z_i = z_j \:|\: c_i \in {\mathcal P}, \: c_j \in {\mathcal N}, \: |a_i - a_j| \leq \delta),
\end{aligned}
\end{equation}
where $\mathcal{P}$ and $\mathcal{N}$ are the positive and negative patients, respectively;  $a_k$ is the age of patient $c_k$, and, for a given model, $z_k \in \mathbb{R}$ is the model's cognitive impairment prediction for patient $c_k$. The Challenge compared patients i.e., within $\delta = 2$ years, to reduce age confounding.

\subsection*{Challenge Participants and Team Selection}

From the 92 teams with working code, we identified 41 algorithms for a meta-analysis review with AC-AUROC $> 0.70$ and/or standard AUROC $> 0.75$. These thresholds were set to define a clinically meaningful standard of performance for this work and were finalized before the final results were available for all teams. The AC-AUROC threshold of $0.70$ was defined at the lower bound of a ``fair'' discriminator for diagnostic accuracy studies \cite{corbacioglu-2023}. The standard AUROC threshold of $0.75$ falls in the middle of the ``fair'' category (ranging from $0.70$ to $0.80$) for clinical screening, and matches the AD and related dementia disorders AUROC found using only demographics (comorbidities, age, and sex) in the 50-64 age group by Li et al. \cite{lig-2023}. The official Challenge used AC-AUROC as the primary metric of evaluation, but to facilitate analyses over a wider range of performance, we selected standard AUROC as a secondary metric, based on its frequent use in existing literature for similar tasks \cite{corbacioglu-2023}. A total of 10 teams met criterion (1), while 40 teams met criterion (2), with a union of 41 teams. While only teams who presented at the 2026 Computing in Cardiology (CinC) conference were considered for placement in the competition, this work includes final submissions from any team with working code that met the outlined criteria. Although the standard AUROC was used for team selection, this work centers AC-AUROC as the single metric for comparing team performance. All final submissions are denoted by a unique four-digit identifier assigned in the order of codebase submission.

\begin{figure*}[htbp]
      \centering
      \includegraphics[width=0.8\textwidth]
      {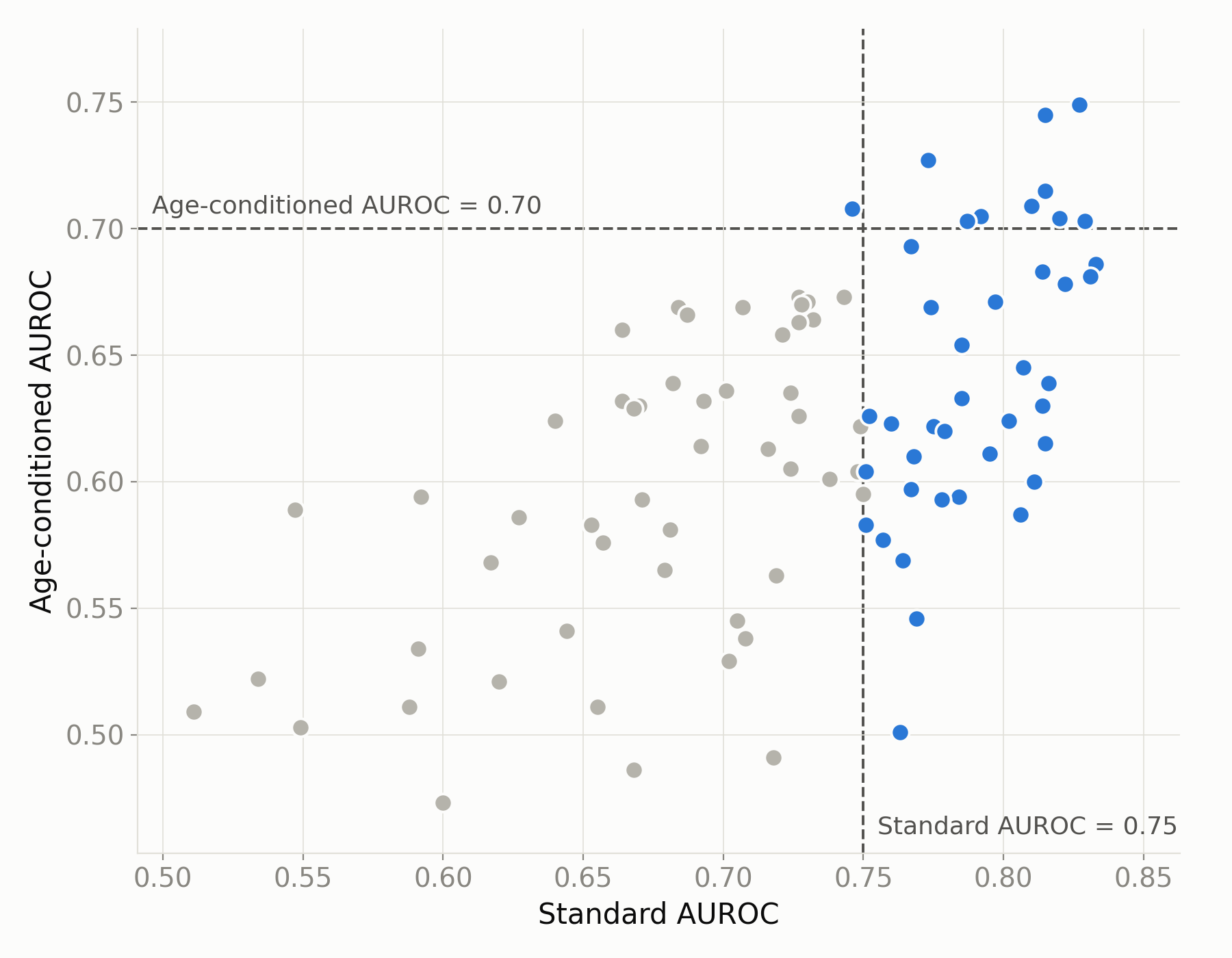}
      \caption{\textbf{Model Inclusion Criteria.} A scatter plot of each final codebase in the Challenge represented as one point. Submissions included in this analysis are colored blue, while ineligible submissions are colored gray.}
    \label{fig:model_inclusion}
\end{figure*}

\subsection*{Hand-Crafted Rubric}

The core aim of this meta-analysis is to determine which model architectures, training objectives, signal inputs, annotated inputs, and demographics are most associated with higher AC-AUROC in a task of cognitive impairment prediction from single-night PSG. To contextualize each team's final submission, we developed a hand-crafted, 26-item rubric. Each element of this rubric describes a modeling decision represented as a binary indicator. For example, element five of the rubric describes the use of a convolutional neural network (CNN); all teams that use a CNN in any part of their final model receive a \textbf{True} indicator in element five of their rubric vector. Populating the rubric vectors for all selected final submissions produces a $41 \times 26$ dimensional matrix $R \in \{0,1\}^{41 \times 26}$ that describes the high-level decisions made by each team. 

Some of the rubric elements are not independent. For example, element one of the rubric describes the use of a classical machine learning model, while element two describes the use of a decision tree classifier. All codebases that are positive for element two are also positive for element one. However, submissions that use logistic regression, support vector machines, or any other classical machine learning model (as described in S1 Appendix), but do not use a decision tree classifier, will only have element one set to \textbf{True}. An element was marked positive only if it was reachable from the submission's training and inference code and affected the model. Only elements that were used in the final model or could be conditionally activated upon inference were set to positive.

\begin{table*}[htbp]
\centering
\caption{Rubric used to encode the shipped pipeline of each of the 41 top-performing teams. $n$ is the number of teams with the element present.}
\label{tab:rubric}
\footnotesize
\renewcommand{\arraystretch}{1.1}
\begin{tabularx}{\textwidth}{@{}r >{\raggedright\arraybackslash}p{3.3cm} >{\raggedright\arraybackslash}X r@{}}
\toprule
\# & Element & Definition & $n$ \\
\midrule
\multicolumn{4}{@{}l}{\textit{Model architecture}} \\
1  & Classical ML Pipeline          & A fitted non-neural model (e.g., logistic regression, ridge regression, linear discriminant analysis, support vector machine, XGBoost, LightGBM, histogram gradient boosting, random forest, CatBoost, ExtraTrees) & 35 \\
2  & Decision Tree Classifier$^{a}$ & A tree-based model, such as a random forest or gradient boosting & 25 \\
3  & Neural Network Pipeline        & A neural network, whether trained or pretrained & 21 \\
4  & Transformer Network$^{b}$      & Attention-based (transformer) layers & 16 \\
5  & Convolutional Network$^{b}$    & The pipeline contains convolutional layers & 14 \\
6  & Recurrent Network$^{b}$        & The pipeline contains recurrent layers, such as an LSTM or GRU & 4 \\
7  & FM Derivative                  & The team builds on an existing pretrained foundation model by fine-tuning it or adding a classifier to its outputs & 11 \\
\midrule
\multicolumn{4}{@{}l}{\textit{Training objectives and pipeline}} \\
8  & Fusion Modeling & The pipeline combines two or more paradigms (classical ML, neural network, foundation model), by blending their predictions or by feeding one paradigm's output into another & 15 \\
9  & Representation Learning        & The team trains a representation of the data with its own objective (e.g., self-supervised, contrastive, or autoencoding) before downstream classification & 4 \\
10 & Feature Extraction             & The team computes its own features from the physiological signals, such as band power, heart rate variability, or spindle density & 31 \\
11 & Sequential Learning            & Windowed inputs in temporal order for learning patterns across time & 12 \\
\midrule
\multicolumn{4}{@{}l}{\textit{Signal inputs}$^{c}$} \\
12 & EEG Inputs                     & Electroencephalography signals or derived features & 35 \\
13 & ECG/EKG Inputs                 & Electrocardiography signals or derived features & 24 \\
14 & EOG Inputs                     & Electrooculography signals or derived features & 12 \\
15 & EMG Inputs                     & Chin, arms, or leg electromyography signals or derived features & 18 \\
16 & Respiration Inputs             & Chest or abdominal respiratory effort signals or derived features & 16 \\
17 & Airflow Inputs                 & Thermal, pressure, or PAP airflow signals or derived features & 15 \\
\midrule
\multicolumn{4}{@{}l}{\textit{Annotation inputs}} \\
18 & Human Annotations              & Annotations manually scored by sleep technicians & 3 \\
19 & CAISR Annotations              & Automated annotations from CAISR & 36 \\
20 & Sleep Staging Inputs           & Sleep-stage annotations as features or to segment signals by stage. & 36 \\
21 & Arousal Inputs                 & Arousal event annotations such as brief awakenings & 30 \\
22 & Respiratory Event Inputs       & Respiratory event annotations such as apneas and hypopneas & 29 \\
23 & Limb Movement Inputs           & Limb movement event annotations such as periodic limb movements & 27 \\
\midrule
\multicolumn{4}{@{}l}{\textit{Demographics}} \\
24 & Demographic Inputs             & At least one demographic variable (age, sex, race, ethnicity, or BMI) is used & 38 \\
25 & Age Inputs                     & Age is a feature directly fed to the model & 38 \\
26 & Age-Confound Handling          & The pipeline accounts for age in training or prediction beyond using it as an input, for example through age-matched training, age-adjusted features, or an age-targeted loss & 23 \\
\bottomrule
\end{tabularx}
\par\smallskip
\begin{minipage}{\textwidth}
\footnotesize
$^{a}$Subset of element 1. \quad
$^{b}$Subset of element 3. \quad
$^{c}$CAISR outputs derived from a signal count as annotation inputs, not as use of that signal.
\end{minipage}
\end{table*}

Each team submitted their codebases with defined file entry points established by the challenge organizers. To enable the codebase comparisons of all 41 selected teams, we tasked Anthropic's Claude Opus 5 \cite{Anthropic2026Claude} with recursively identifying the Python functions called when training and evaluating the final model, starting from the known entry points. This was necessitated by large quantities of unused files, functions, and libraries in many of the final submissions. Once Claude Opus 5 traced every function used in a team's final model, we prompted it to fill out the hand-crafted rubric for each team and document the exact files and lines of code it used to decide for each element. After Claude Opus 5 scored each submission on the hand-crafted rubric, we manually checked each element for each team using the documented evidence. Several inconsistencies were found and corrected throughout this process, almost all of which were categorized as misalignments with the rubric interpretation. Table \ref{tab:rubric} describes the final description of each element after all iterations and corrections were made.

\subsection*{Hand-Crafted Architectural Taxonomy}

In addition to the rubric-based scoring, we defined a codebase taxonomy based solely on the broader architectural elements described by the rubric. This taxonomy was designed to help distinguish between architectural styles through five classes:

\begin{enumerate}[label=\Alph*.]
    \item \textbf{Single-paradigm classical ML}: no neural network or foundation model contributions anywhere in the pipeline (20 teams)
    \item \textbf{Single-paradigm neural networks}: no classical ML or foundation model contributions anywhere in the pipeline (3 teams)
    \item \textbf{Multi-paradigm classical + neural network}: a classical ML and neural network fusion without foundation model contributions anywhere in the pipeline (7 teams)
    \item \textbf{Multi-paradigm foundation model + classical ML or neural network}: a frozen pretrained foundation model with classical ML or neural network fusion in the pipeline (8 teams)
    \item \textbf{Single-paradigm foundation model}: a network trained on top of frozen foundation-model embeddings is treated as part of the foundation-model paradigm, with no classical ML or other neural network contributions anywhere in the pipeline (3 teams)
\end{enumerate}

\subsection*{Rubric-Based Hierarchical Clustering and Multi-Dimensional Scaling}

While the hand-crafted taxonomy delineates the broad architectural decisions between codebases, we employed hierarchical clustering techniques to form dendrogram representations based on the entire 26-element rubric. We defined the metric of comparison as the Jaccard distance of the rubrics between each pair of teams:

\begin{equation}
    \text{Jaccard Distance}_{a,b} = 1 - \frac{\left|R_a \cap R_b\right|}{\left|R_a \cup R_b\right|},
\end{equation}
where $R_a$ and $R_b$ are the binary rubrics for any two distinct teams $a$ and $b$. Using the Jaccard distance, we applied the unweighted pair group method with arithmetic mean (UPGMA) algorithm \cite{sokal-1958} to construct the hierarchical clusters based on the average linkage. Cophenetic correlation was used to evaluate the dendrogram's preservation of the original Jaccard distances between codebases. Once the dendrogram was constructed from the bottom up, cuts from the top down were made to produce the final clusters. We established a rule to set the final number of clusters, $K$, as the smallest number at which the largest cluster splits into two parts, each at least 20\% of that cluster's size.

To facilitate the visualization of these rubric-derived codebase distances, we used the scaling majorization of a complicated function (SMACOF) algorithm \cite{deleeuw-1977} to perform multi-dimensional scaling (MDS) onto a two-dimensional coordinate system. This process aims to preserve the original pairwise Jaccard distances and is evaluated using Kruskal stress, a measure of the distortion between the original distances and the Euclidean distances shown in the two-dimensional plot. Notably, the hierarchical clustering and MDS in this work are techniques to visualize the similarities of the final team submissions. In addition to forming these visualizations, we also ran performance correlations on each rubric element and combination of elements to determine the prediction power of different signal inputs, architectures, training objectives, and demographics on AC-AUROC.

\subsection*{Library Call-Based Hierarchical Clustering and Multi-Dimensional Scaling}

Independently of the rubric-based hierarchical clustering and MDS, we hypothesized that the set of function calls each codebase makes could reveal relevant architectural or signal processing trends with respect to AC-AUROC. Instead of an AI approach to tracking library calls, we employed the Python \texttt{ast} module to recursively track all function calls starting at the known Challenge training and model inference files. This recursive file-searching approach discards unused experiments or model variants, many of which were present through the final submissions. Because many teams applied pre-trained foundation models to this task, we decided to count imports to any third-party model as a single API call, and did not register the function calls used within that third-party model as calls made by the submitting team. For every function call, the full library path was documented and stored (e.g., \texttt{sklearn.ensemble.RandomForestClassifier}). Additionally, given the standardized challenge template and accompanying imports, a function call is removed from a team's list if it exists only in a code fragment whose abstract syntax fingerprint can be found in any of the template files.

For clarity of function call grouping, we defined a set of parent libraries that accounted for many of the function calls. These are described in Table \ref{table:library_classes} and are only used for visual comparison in Figure \ref{fig:function_clusters}. The function groupings were weighted for computation of codebase distance as described below.

\begin{table*}[htbp]
\centering
\caption{Grouping of Parent Libraries. Foundation models whose source code was copied into a team's repository were counted as one call per team, like installed packages.}
\centering
\resizebox{\textwidth}{!}{
\begin{tabular}{lp{6.5cm}ccc}
\noalign{\hrule height 1pt}
    Group & Packages & Total Calls & Distinct Calls & \# Teams \\[0.02em]
\noalign{\hrule height 0.7pt}
    PyTorch & \texttt{torch, einops, onnxruntime} & 418 & 130 & 20 \\
    \hline
    NumPy/SciPy & \texttt{numpy, scipy} & 1,610 & 227 & 40 \\
    \hline
    scikit-learn \& boosting & \texttt{scikit-learn, LightGBM, XGBoost, CatBoost, imbalanced-learn, statsmodels, Optuna} & 243 & 72 & 40 \\
    \hline
    pandas & \texttt{pandas} & 108 & 17 & 27 \\
    \hline
    Biosignal tools & \texttt{MNE, NeuroKit2, YASA, edfio, AntroPy, ssqueezepy, pyEDFlib, nolds, Luna (lunapi), pyHRV} & 60 & 31 & 18 \\
    \hline
    Foundation model packages & \texttt{SleepFM, Philosopher's Stone, LPSGM, PROPHECG, Hypnos, TabPFN, TabFM, MOMENT (momentfm)} & 17 & 14 & 11 \\
    \hline
    Other third-party & \texttt{joblib, tqdm, matplotlib, seaborn, loguru, h5py, NetworkX, PyYAML, CuPy, Weights \& Biases, PyArrow, psutil} & 147 & 54 & 38 \\
    \hline
    Python standard library & 47 modules (\texttt{os, json, pathlib,} etc.,) & 538 & 155 & 40 \\
\noalign{\hrule height 1pt}
\end{tabular}
}
\label{table:library_classes}
\end{table*}

Of the 41 eligible codebases, 40 were written in Python, allowing direct comparison between library calls. The remaining team (2347) was written in MATLAB and was excluded from this portion of the analyses. The result of this recursive search across 40 teams is a set of all function calls made, for which every team has a binary indicator for each function. However, because many API calls were used frequently among teams, we used term frequency$-$inverse document frequency (TF$-$IDF) weighting to make rare calls count more than common ones. This prevents popular calls such as \texttt{numpy.mean} or \texttt{sklearn.pipeline.Pipeline} from inflating the function call similarities between codebases within similar architectural taxonomies. Then, we defined the metric of comparison between each pair of team submissions as the cosine distance of the TF-IDF-weighted function call vectors:

\begin{equation}
    \text{Cosine Distance}_{a,b} = 1 - \frac{F_a \cdot F_b}{\|F_a\|\space\|F_b\|},
\end{equation}
where $F_a$ and $F_b$ are the function call vectors for any two distinct teams $a$ and $b$ and $||\cdot||$ is the L2 norm. Using the cosine distance instead of Jaccard distance as the measure of comparison, we applied an identical hierarchical clustering and MDS framework as for the rubric-based analyses.

\subsection*{Statistical Analysis}

With 41 teams, we found that several rubric elements and taxonomy branches contained only three or four submissions. The AC-AUROC distribution is also bounded and contains a low outlier (0.50). To account for this, we used rank-based tests and permutation inference throughout our analyses, and did not rely on normal distribution assumptions. Permutation p-values were computed as $(b + 1)/(N + 1)$, where $b$ is the number of permuted test statistics at least as extreme as the observed one, and $N$ is the total number of permutations \cite{phipson-2010}. Unless stated otherwise, all tests were two-sided with a permutation significance threshold of $p<0.05$, and all FDR adjustments applied Benjamini-Hochberg corrections with a decision threshold of $q<0.10$.

When assessing the taxonomic branch associations with performance, we tested whether AC-AUROC differed across the five taxonomic branches with a Kruskal–Wallis test. The taxonomy is a nominal grouping with unequal and small branch sizes (3–20 teams), so a rank-based test was used. Because the approximated H-statistic is unreliable when some groups have only three members, we also computed a permutation p-value. Team scores were randomly reassigned to branches of the observed sizes 100,000 times. We also estimated the amount of rank variance that can be explained by taxonomic branch membership using the effect size $\epsilon^2$. To determine whether any of the taxonomic branches drove a significant change in AC-AUROC, each branch was compared with all remaining teams using two-sided Mann–Whitney U tests, with FDR corrections applied across the five comparisons. We chose one-versus-rest as the primary analysis, but also present pairwise branch comparisons as a secondary analysis to be interpreted with caution due to the low team count in some of the branches. In the one-versus-rest tests, pooling the remaining teams gives each comparison a stable reference group and keeps the family to five tests. The effect size $r$, measured through rank-biserial correlation, equals the probability that a randomly chosen team in the branch outscores a randomly chosen team outside it, minus the reverse probability.

For associations between individual rubric elements and AC-AUROC, we only tested an element if it contained four or more teams in its smallest binary group. Two pairs of rubric elements (1: CAISR Annotations / Sleep Staging Inputs, and 2: Demographic Inputs / Age Inputs) were already found to be indistinguishable in this set of 41 teams, with each pair counting as one element, totaling 24 testable features. Then, using the four-or-more team criterion, we excluded Human Annotations and Demographic/Age Inputs from the individual rubric element analyses, leaving 22 features to be tested. Teams with and without each element were compared with a two-sided Mann–Whitney U test, and we derived the p-value from 20,000 permutations of the outcome ranks between the two groups. The effect sizes were the rank-biserial correlation and the difference in group means, with a 95\% percentile bootstrap confidence interval (10,000 resamples within each group). With 22 comparisons, we applied Benjamini–Hochberg correction and set a significance threshold of $0.10$. For additional statistical defensibility, we performed a drop-one sensitivity analysis on all elements with a corrected $q<0.10$ to determine whether any one team was driving the significant association. Each element with corrected $q<0.10$ was therefore re-tested 41 times, and an element was only considered robust if the largest of these p-values stayed below $0.05$. 

In addition to the individual rubric elements, pairwise element interactions were also tested for associations with AC-AUROC. To determine whether one rubric element's association with performance depended on another, we fit a least-squares model for each pair of testable elements $a$ and $b$:

\begin{equation}
    \text{Age-Conditioned AUROC} \sim \beta_0 + \beta_1a + \beta_2b + \beta_3(a \times b).
\end{equation}

With binary elements $a$ and $b$, $\beta_3$ is a difference-in-differences, or the effect of element $a$ among teams with element $b$, minus its effect among teams without $b$. We required all four combinations of the two elements to contain at least three teams in order to prevent $\beta_3$ from depending on one or two teams. We then tested the resulting difference-in-differences using the Freedman-Lane permutation procedure with 10,000 permutations. Freedman-Lane was selected because of its ability to test a single coefficient while leaving the main effects in place. Benjamini–Hochberg multiple comparison correction was applied for the 118 eligible element pairs with a significance threshold of $0.10$. Similarly to the individual rubric associations with performance, we sought to determine whether any individual teams were driving a statistically significant interaction association with performance, and repeated a drop-one sensitivity analysis for any interaction pair with a corrected $q<0.10$. A pair was only reported as significant and robust if the largest drop-one p-value stayed below $0.05$.

After computing the hierarchical clustering and MDS visualizations for the rubric vectors and TF-IDF-weighted function call vectors, AC-AUROCs of the two largest clusters within each dendrogram were compared with two-sided exact Mann–Whitney U tests. FDR correction was applied across the two outcomes within each tree, enabling the investigation of rubric or library cluster associations with performance. When quantifying associations between code distance and AC-AUROC distance, we used the Pearson correlation over all 780 team pairs (40 teams because one was excluded due to a Python code requirement). Notably, these pairs were not independent since each team appears in 39 pairs, so statistical significance was derived by permuting the AC-AUROC among teams for 10,000 iterations while keeping the function call cosine distances fixed. We tested the agreement between function call cosine distances and rubric-based Jaccard distances in the same way, permuting the rows and columns of one matrix together for 10,000 permutations. Finally, to determine whether function call similarity predicts performance beyond rubric-based similarity, and vice versa, we performed partial Mantel tests. In this test, both the AC-AUROC and function call cosine distance were residualized on the rubric-based Jaccard distance before running correlations, and the reverse was performed to assess rubric similarity irrespective of library calls. Scores were again permuted 10,000 times and validated with a drop-one sensitivity analysis where findings were treated as robust if every drop-one p-value remained $<0.05$.

\section*{Results}

\subsection*{Age Alone as a Predictor of Cognitive Impairment}

\begin{figure*}[htbp]
      \centering
      \includegraphics[width=0.6\textwidth]
      {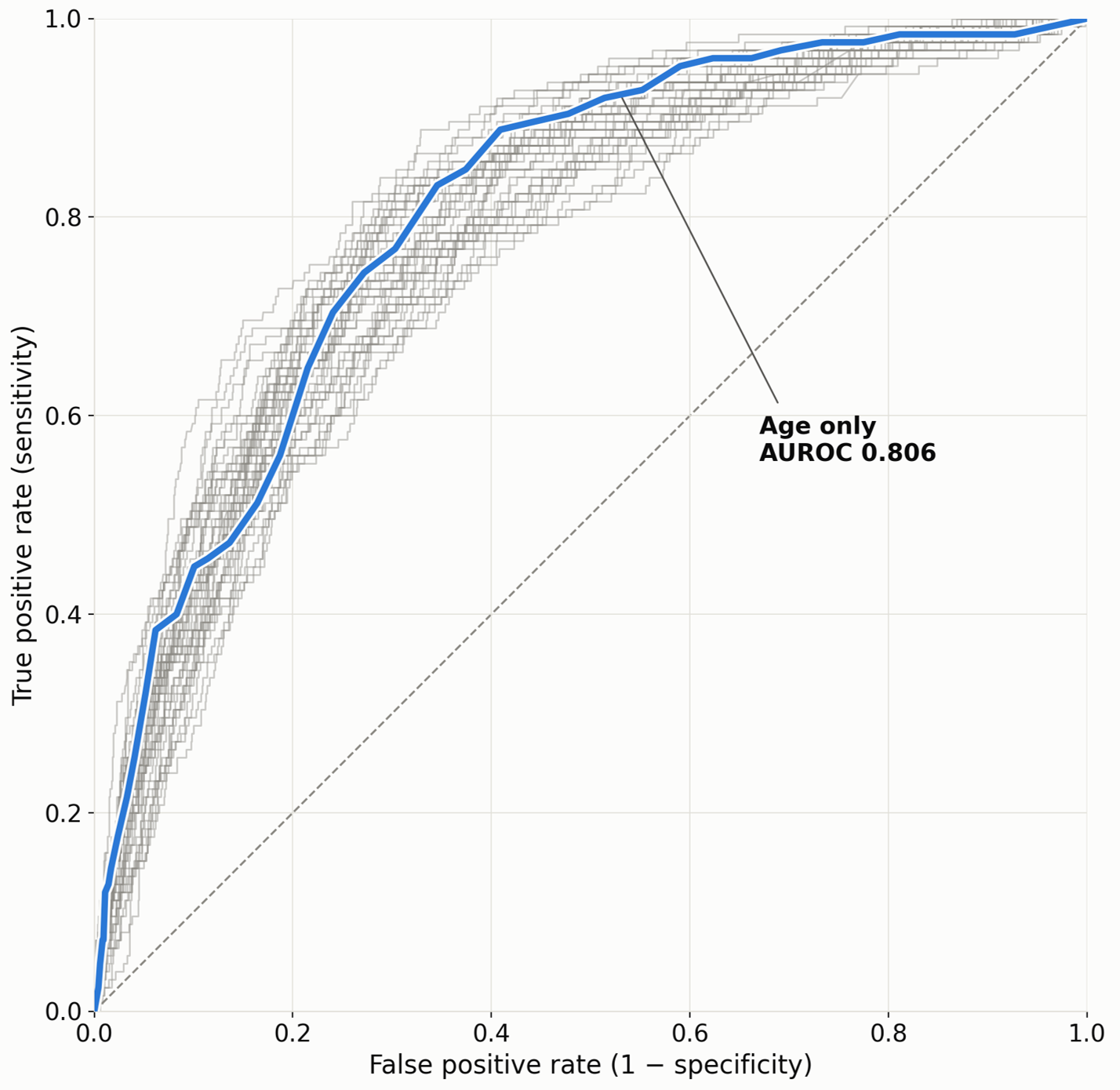}
      \caption{\textbf{Standard AUROC of Age-Only vs. Teams.} ROC curves for the 41 analyzed submissions are shown in gray, and an age-only reference is shown in blue (chronological age used directly as the risk score) on the test set.}
    \label{fig:age_only}
\end{figure*}

The primary objective of the 2026 PhysioNet Challenge was to determine whether PSG recordings contain enough disorder-specific information to predict cognitive impairment years in advance. With age as a known predictor of cognitive decline, accounting for age confounds enables clinically meaningful scoring since, in clinical contexts, accurate comparisons between participants with similar ages are necessary. As shown in Figure \ref{fig:age_only}, age alone as a predictor of cognitive impairment achieves a standard AUROC of $0.806$, outperforming 25 of the 41 teams (median AUROC of $0.787$) also shown in the figure. While age should not necessarily be disregarded as a feature, standard AUROC is shown not to be a useful metric of performance in this task because of the age confounding in cognitive impairment predictions.

With the AC-AUROC measure defined for the Challenge, patient age as the sole predictor achieves only an AC-AUROC of $0.532$, which is lower than that of 40 of the 41 teams (median AC-AUROC of $0.633$) selected for this meta-analysis. This demonstrates the role of AC-AUROC as a useful metric that enables model comparison based on what is learned from the PSG recordings, rather than on age.

\subsection*{Taxonomic Association with Performance}

Before identifying the individual elements of a codebase, we sought to determine whether an association exists between a codebase's broader architectural taxonomy and its AC-AUROC on the holdout set. We first performed a Kruskal-Wallis test with and without permutation to quantify the rank variance explained by taxonomic branch membership alone. A significant H-statistic of $10.5$ was found ($p=0.033$). This result was confirmed by the 100,000-permutation p-value of $0.021$, showing that at least one taxonomic branch has a statistically different mean or distribution from the other branches. This test also revealed that the taxonomic branch alone explains $26\%$ of the rank variance. 

\begin{figure*}[htbp]
      \centering
      \includegraphics[width=0.95\textwidth]
      {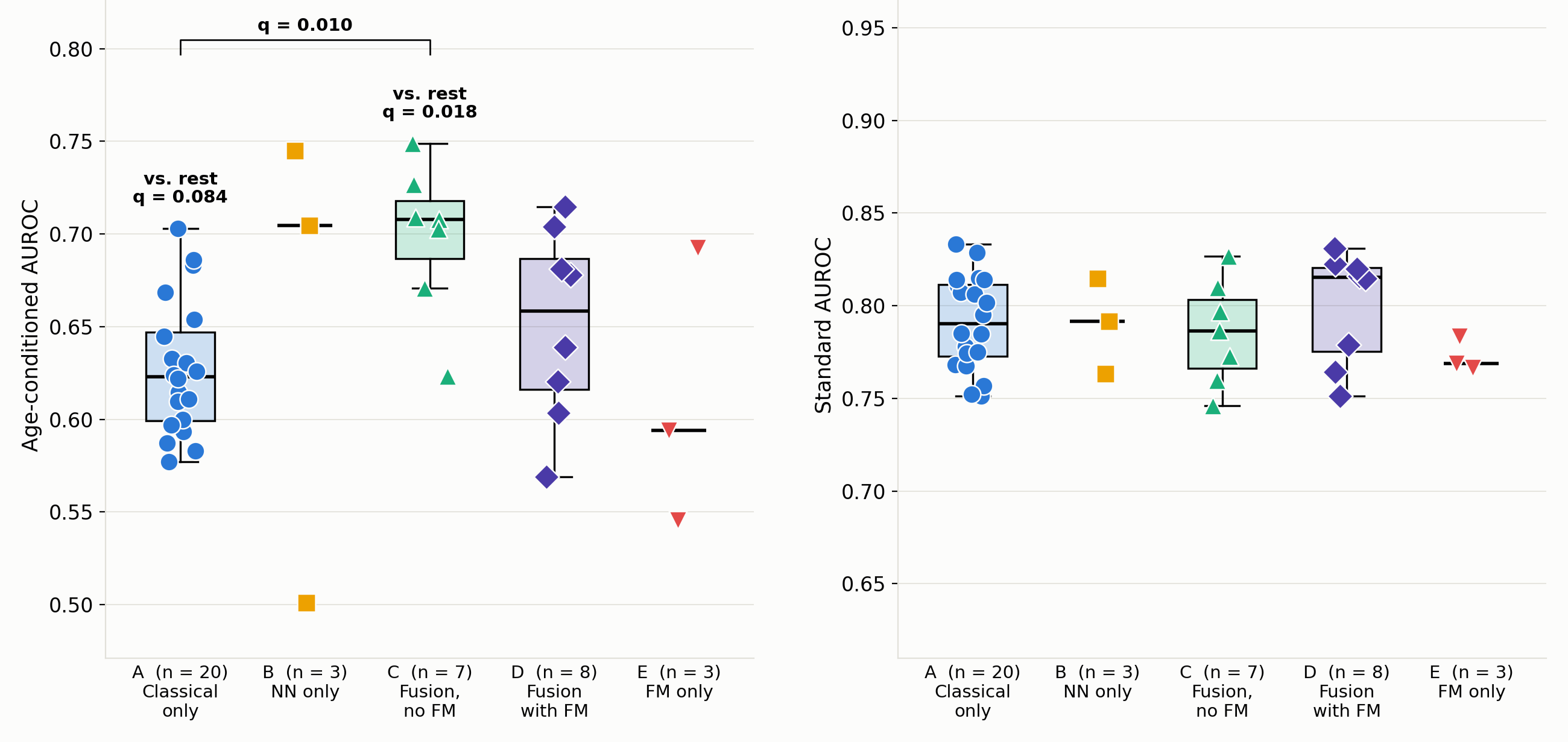}
      \caption{\textbf{Comparison by Taxonomic Branch.} Boxplots showing taxonomic branch comparisons for AC-AUROC (left) and standard AUROC (right), where each point is one team. Branches B and E (three teams each) show the median as a line. Labels give FDR-adjusted q-values for two-sided Mann–Whitney U tests of each branch against all other teams, and the bracket gives the only significant pairwise comparison.}
    \label{fig:taxonomic_comparison}
\end{figure*}

We show the mean AC-AUROC by branch in Figure \ref{fig:taxonomic_comparison}. Branch C, denoting classical ML and neural network fusion without pre-trained foundation model use, achieves the highest median AC-AUROC, while Branch E, denoting single-paradigm foundation model application without any classical ML, shows the lowest median. However, to determine whether these distributions were statistically distinct from the others, we performed a series of Mann-Whitney U tests between each branch and all other teams, performing FDR correction on our findings. Branch C was found to have a statistically higher median and distribution than all other pooled branches ($r=+0.68$, $q=0.018$), demonstrating an association between custom fusion approaches without frozen foundation model use and AC-AUROC. Branch A was found to have a significantly lower distribution when compared to all other branches ($r=-0.39$, $q=0.084$), suggesting a negative association between single-paradigm classical machine learning architectures and AC-AUROC. There were no such associations for standard AUROC. When running the secondary pairwise comparisons between each branch, only the branch A and C distributions were found to be significantly different after FDR correction (A$<$C, $r=-0.80$, $q=0.0098$).

\begin{figure*}[htbp]
      \centering
      \includegraphics[width=\textwidth]
      {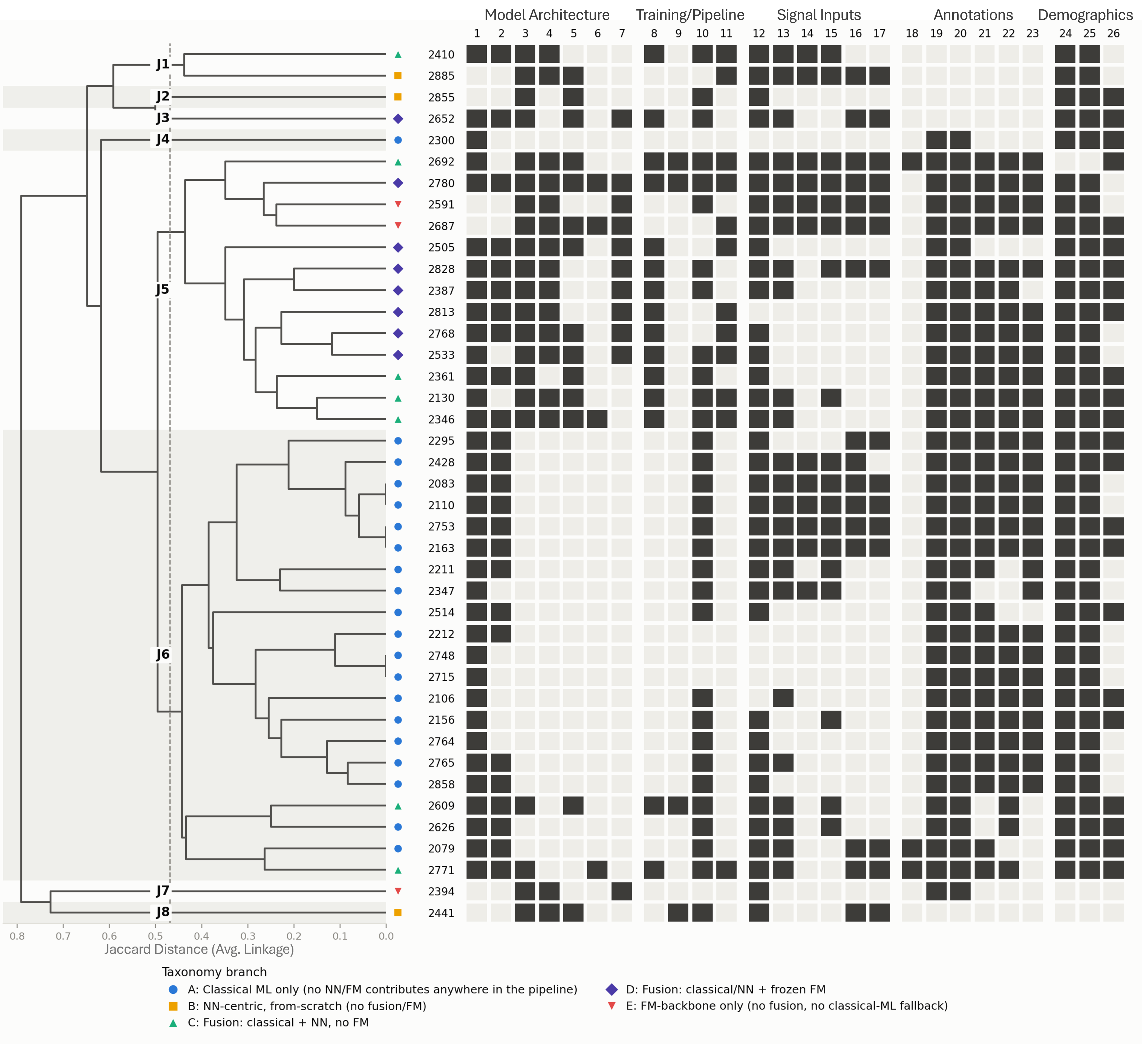}
      \caption{\textbf{Hierarchical Clustering of Rubric Matrix $R$.} The dendrogram (left) was constructed with cophenetic $r=0.83$, resulting in eight distinct clusters using the techniques described in the methods. The full 26-element vector is displayed for each team, in the same order described in Table \ref{tab:rubric}. Rubric elements in black are True.}
    \label{fig:rubric_clusters}
\end{figure*}

\subsection*{Rubric Elements Associated with Performance}

To determine which rubric elements were most associated with higher AC-AUROC, we compared the teams with each standalone element to teams without it using Mann-Whitney U tests and Benjamini-Hochberg false discovery rate (FDR) correction. Before running these tests, we identified two pairs of rubric elements that were identical for all 41 teams: 1) CAISR annotations and sleep staging inputs, and 2) demographic inputs and age inputs. Because the within-pair elements are identical across teams and conceptually related, we treated each of these pairs as one feature. 

Among all standalone rubric elements, only two features were found to be strongly associated with AC-AUROC, surviving FDR correction ($q<0.10$). Final models that employed a custom representation learning approach were found to have the strongest positive association with performance ($r=+1.0$; $p=0.0001$; $q=0.002$). Given that only four of the final submissions met the criteria for custom representation learning, we re-tested this finding with each team dropped in turn, and in every case, the result remained significant. The only other statistically significant element found was a strong negative correlation between EOG inputs and AC-AUROC ($r=-0.53$; $p=0.007$; $q=0.074$). We repeated the same team-level dropping for this element, and similarly found that no one team dominated this finding. 

While the negative relationship between EOG and AC-AUROC could reflect a contradiction with other cognitive impairment markers or poor generalization of ocular sleep patterns, it may instead be indicative of insufficient multi-modal integration. Teams that included EOG averaged 5.6 (out of six) total input modalities, while teams that did not use EOG averaged 1.8 modalities. Within the scope of this work, we cannot separate the EOG rubric element from input breadth. However, within the nine teams that included all possible input modalities, lower performance among them was concentrated only in the seven teams that used neither representation learning nor multi-paradigm fusion modeling (AC-AUROC of 0.577 vs. 0.659 for the 34 other teams). While this does not prove that representation learning and fusion modeling are required for broad multi-modal cognitive impairment prediction, our findings in the 2026 PhysioNet Challenge show that using all six available input modalities without an established way to combine the inputs is associated with lower AC-AUROC.

Four other rubric elements were found to be associated with performance, but did not survive FDR correction: fusion modeling ($r=+0.47$; $p=0.015$; $q=0.106$), convolutional neural networks ($r=+0.43$; $p=0.026$; $q=0.141$), neural network pipelines ($r=+0.39$; $p=0.032$; $q=0.141$), and feature extraction ($r=+0.43$; $p=0.044$; $q=0.161$), all of which were positively correlated with AC-AUROC. As standalone elements, foundation model derivatives, transformer networks, decision tree classifiers, classical ML pipelines, sequential learning, CAISR annotations / sleep staging, ECG inputs, and respiratory event annotations were all found to have no detectable association with AC-AUROC ($q>0.70$) within the context of the 41 teams evaluated.

In addition to the standalone rubric element correlates, we explored the pairwise interactions between rubric elements to determine whether one feature's association with performance was reliant on the presence of a different element. To do this, we fit a simple least-squares model: $\text{AC-AUROC}~\sim~a~+~b~+~a\times b$, where $a$ represents one binary rubric element, and $b$ represents another. A constraint of only testing rubric feature interaction pairs with at least 3 teams in each of the four feature combinations was established a priori to prevent estimates being made from only one or two teams. This rule made the representation learning, recurrent neural network, CAISR annotation / sleep staging, human annotation, and demographic input / age input elements ineligible for any interaction test. Of the 118 eligible pairwise interactions, eight were found to be statistically significant after surviving Benjamini-Hochberg FDR correction and an individual team dropping check, where the $p<0.05$ finding was upheld after removing each team separately to ensure single-team-dependent trends were not miscategorized as group-level findings. Of the eight significant pairs, seven of them can be categorized into three interpretable groups, each with a central shared element:

\begin{enumerate}
    \item Fusion modeling $\times$ modality: The interactions showed strong positive performance correlations between fusion modeling $\times$ ECG ($+0.126$; $q = 0.009$) and EMG ($+0.117$; $q = 0.009$) inputs. Fusion modeling $\times$ EOG and respiration inputs were both just short of the cutoff (both $q=0.107$).
    \item Classical ML $\times$ modality: The interaction coefficients showed strong positive performance correlations between classical ML $\times$ ECG, EMG, and EOG inputs ($q = 0.009 - 0.042$).
    \item Sequential learning $\times$ annotation: The interaction coefficients showed positive performance correlations between sequential learning $\times$ arousal ($q=0.031$) and limb movement ($q=0.063$) annotations.
\end{enumerate}

The remaining significant interaction was convolutional neural networks $\times$ feature extraction ($+0.140$; $q=0.009$), showing a strong positive association. Notably, out of the ten teams found to use convolutional networks and handcrafted electrophysiological feature extraction, four of them were the only teams using custom representation learning. The interaction groups present a potential interpretation. These findings support that multi-modal inputs are best described within a fusion modeling pipeline, and that including classical ML may improve the expression of these signals after mixing. The sequential learning interactions also suggest that arousal and limb movement events may only positively contribute to cognitive impairment prediction when their temporal structure is preserved. However, without mechanistic insight or proof, we present the sequential learning $\times$ annotation findings as hypothesis-generating, rather than definitive.

\begin{figure*}[htbp]
      \centering
      \includegraphics[width=\textwidth]
      {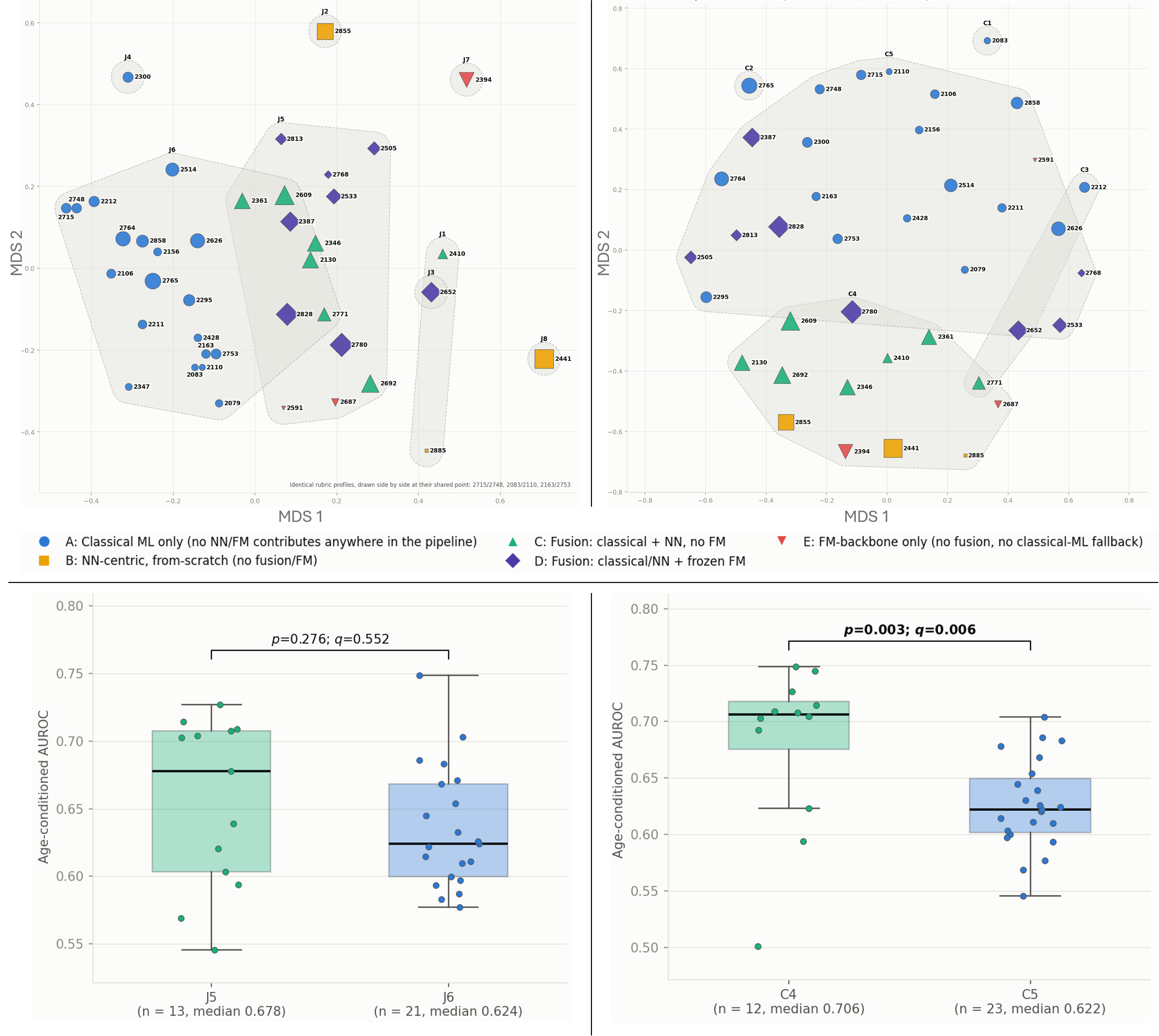}
      \caption{\textbf{Multi-Dimensional Scaling and Cluster Distributions.}
      The MDS clusters for the rubric-based hierarchical clustering (top left) were formed in the two-dimensional space with $\text{Kruskal stress} = 0.22$. The MDS clusters for the library call hierarchical clustering (top right) were formed with $\text{Kruskal stress} = 0.36$. These two portions of the figure denote each team using the architectural taxonomy for visual clarity and interpretability, but we computed the cluster assignments and distances solely on the Jaccard distance and Cosine distance, respectively. The size of the taxonomy icons are proportional to the relative AC-AUROC, where the bigger icons denote better performance. The boxplots of the two largest rubric-based clusters (bottom left) show the distribution of AC-AUROC between J5 and J6. The boxplots of the two largest library call-based clusters (bottom right) show the distribution of AC-AUROC between C4 and C5.}
    \label{fig:mds}
\end{figure*}

Figure \ref{fig:rubric_clusters} supports rubric findings, showing that the rubric-based hierarchical clustering primarily discriminates between classical ML only approaches and fusion pipelines. This rubric-driven distinction, formed independently of the taxonomic branches, also shows that teams with similar AC-AUROC on the test set are relatively close together in many cases. While the distributions between the two largest clusters (J5 and J6) are not statistically distinguishable ($p=0.276$; $q=0.552$), the medians ($0.678$ vs. $0.624$) and visual representations support the found trend of multi-paradigm (and associated elements) separability, as shown in Figure \ref{fig:mds}.

\subsection*{Library Calls Associated with Performance}

Because the rubric captures hand-crafted design categories, which depend on review judgment and can only reveal effects in the categories chosen, we complemented it with a category-free representation of the design decisions made in each codebase. We achieved this by building a profile of library calls that cover a total of 700 distinct functions across all final submissions. This asks whether an objective view of implementation is associated with performance, and whether it agrees with the rubric-based findings. A Mantel correlation test revealed that teams with similar function call profiles (measured through cosine distance) had more similar AC-AUROC ($r = 0.20$; $p = 0.002$).

\begin{figure*}[htbp]
      \centering
      \includegraphics[width=\textwidth]
      {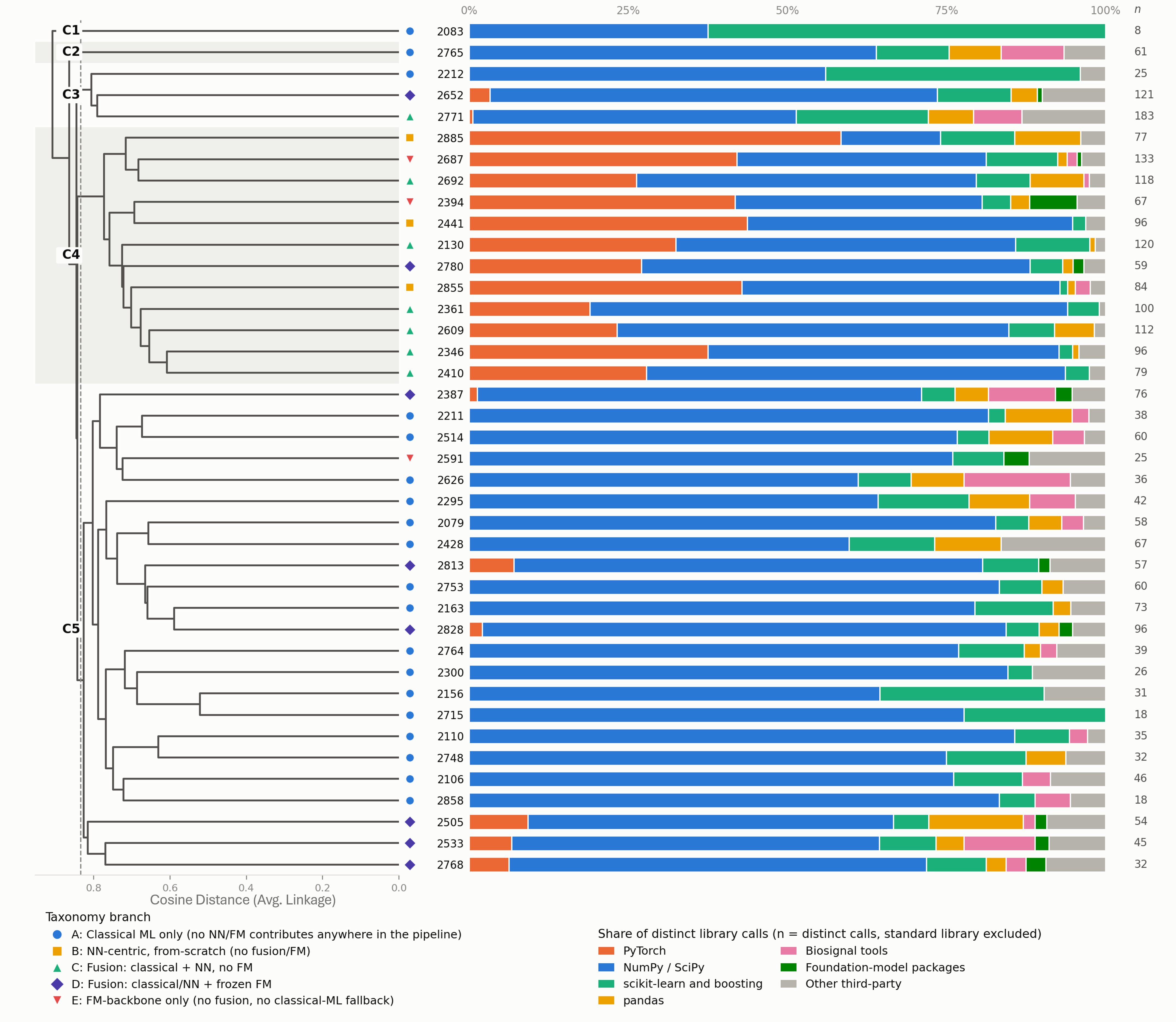}
      \caption{\textbf{Hierarchical Clustering of Distinct Library Calls.} The dendrogram (left) was constructed with cophenetic $r=0.68$, resulting in five distinct clusters using the techniques described in the methods. The proportion of distinct function calls (right) is categorized for each team according to Table \ref{table:library_classes}. The column $n$ is a count of how many distinct calls were used for each team. Functions from the standard Python library (e.g., \texttt{os}, \texttt{json}, etc.) were not included in this figure.}
    \label{fig:function_clusters}
\end{figure*}

Figure \ref{fig:function_clusters} shows the hierarchical clustering and Figure \ref{fig:mds} shows the MDS for the function call profiles, with similar separation of codebases between classical ML-only and fusion/neural network-centric approaches. In a comparison of the two largest clusters in the API-call tree (C4 and C5), teams that wrote their own PyTorch models (C4) had higher AC-AUROC than teams whose code centered on NumPy and scikit-learn (C5), with medians of $0.706$ and $0.622$, respectively ($p=0.003$; $q = 0.006$). A Mantel test also found that library use overlaps with rubric-defined methodology ($r = 0.32$ between code and rubric distances). However, even after controlling for rubric similarity via Jaccard distance, code similarity remained weakly associated with AC-AUROC (partial $r = 0.147$; $p = 0.024$). Rubric similarity also remained associated after controlling for code similarity (partial $r = 0.156$; $p = 0.042$). The code association was not robust to removing individual teams, so we regard it as suggestive that implementation carries some performance-related information not captured by the rubric, rather than as established evidence.

Code similarity showed the same general pattern as the rubric, but with a weaker signal, and the code and rubric representations were only moderately correlated. This supports the rubric-based findings without providing independent replication, and suggests that an objective code analysis captures only some of the architectural, training objective, signal input, annotation input, and demographic information identified by rubric-based review.

\section*{Discussion}

\subsection*{Implications for Foundation Models}

Our analyses revealed a strong association between custom representation learning and age-conditioned AUROC. While this finding is driven by the outcome of four teams, it is a robust enough measure to maintain significance when any one team is dropped. On the surface, the significance of custom representation learning suggests a logical contradiction in the presence of the evidence that pretrained foundation model use has no measurable correlation with performance. Existing PSG and time-series foundation models used by teams in this challenge, such as SleepFM \cite{thapa-2026}, Philosopher's Stone \cite{ganglberger-2026}, MOMENT \cite{goswami-2024}, Hypnos \cite{carter-2026}, and LPSGM \cite{deng-2024}, are pretrained with representation learning objectives. This naturally produces the question: why does custom representation learning correlate with higher performance in this challenge, while pretrained models that leverage representation learning show no such association? A data-driven answer to this question would require deeper analysis beyond the scope of this work. However, we present a few hypotheses with the intention of sparking discussion surrounding the role and functionality of foundation models for healthcare applications. 

The discrepancy in performance associations between custom representation learning and foundation models could potentially be explained by a misalignment between the original pretraining and the challenge task. Notably, none of the teams that used a foundation model in this challenge fine-tuned the pretrained weights. All models applied were frozen, using the publicly available pretrained weights. This is a defensible decision, given that the purpose of a published large-scale foundation model is to generalize, but it limits our ability to conclude whether potential degrees of task misalignment contributed to foundation model inefficacy. Regarding the metrics being optimized, this challenge scored teams based on AC-AUROC, a metric designed for this challenge in order to minimize the confounding effects of age in a cognitive impairment prediction task. Age is a critical signal when discussing cognitive impairment, and while AC-AUROC does not directly discourage the use of age as an input, it punishes models that over-rely on age encodings for disease predictions. In many PSG foundation models, embedding dependence on age inputs or signal-based age extrapolations is not tracked or penalized. AC-AUROC in the 2026 PhysioNet challenge promotes solutions that form predictions from electrophysiological representations independent of age, while foundation models seldom factor age confounding in training, or may even view it as a strength. In tandem with this possibility, we observe that foundation model use also did not form any measurable association with standard AUROC in the 41 teams evaluated in this work (Mann-Whitney U $q=0.91$).

Original foundation model pretraining may potentially have also been misaligned with the challenge task because of the broader implications of a general-purpose model. A PSG or time series foundation model is designed to produce generalizable embeddings. This instills an implicit requirement for signal representations to contain versatile and non-task-specific information. In the 2026 PhysioNet challenge, participants that developed custom representations knew that the primary downstream objective was cognitive impairment prediction, and could steer their models (through loss terms, inputs, gradients, etc.,) in the direction of task-specific embeddings without violating the requirements for a representation learning objective. While it is out of scope for us to investigate whether the original foundation model pretraining objectives inhibit the specificity of representations for this specific application, we present an open question: \textit{if} the objective of learning embeddings designed to transfer to any downstream application limits the expressiveness and specificity of the formed representations for any one task, what benefit would foundation models provide over task-specific models in healthcare applications?

Finally, we acknowledge the likelihood that a 26-element rubric and function call profile may not capture the full spectrum of design decisions made by any team. In particular, the choices of features reflect our observation of team design choices, but many other choices are valid, and the specific choices of features and clustering approaches with the features may significantly change our results and conclusions from them.

The disconnect between custom representation learning and foundation model use could potentially be a result of an unseen design element not currently described by the rubric or the library call profiles. It is our intention to elucidate the mechanisms of model design that were most associated with higher AC-AUROC, but do not expect to have captured every meaningful combination of decisions. Thus, the custom representation learning models designed in this challenge may include or exclude features that sway their performance when compared to teams that leveraged frozen foundation models, irrespective of metric or training objective alignment. We assert that further investigation is needed.

\subsection*{The Clinical Translation of Cognitive Impairment Prediction from Single-Night PSG}

The 2026 PhysioNet Challenge sought to determine the best approach to MCI, AD, and dementia prediction years in advance using a single night of PSG. This is a salient problem to solve, as the relationship between sleep and neurodegenerative disease is often thought of as a bidirectional relationship \cite{ibrahim-2024}. The findings of this challenge and related works suggest that the analysis of disordered sleep may reveal previously unknown features of neurodegeneration. The AC-AUROC metric provides a form of model comparison that is robust to age-learning shortcuts and establishes electrophysiological signal as the primary driver of prediction. We find multiple solutions that result in AC-AUROC $>0.70$ on the held-out test set to be evidence that cognitive impairment presents in sleep well before patients receive a diagnosis. However, while physiological evidence exists, the top-performing model in this challenge only reaches an AC-AUROC of $<0.75$. This suggests that while sleep may be a worthwhile and evidence-driven approach to better understanding cognitive impairment, a single night of PSG may not contain enough dysfunction-specific signal to qualify as a reliable screening approach.

Some features of clinical PSG may challenge any predictive model. Unlike other measurements such as blood glucose, cardiac ejection fraction, or pulmonary function test measures, which are relatively similar among individuals of the same age and approximate health, PSG can vary greatly between patients with similar conditions and demographics. EEG recordings consistently have individual differences in duration, depth, and stability. Thus, disease-related changes start on a non-uniform background. Many clinical PSGs also track other sleep disorders, which alter the signals across modalities in ways that can overlap with cognitive decline-related sleep dysfunction. Lab night effects should not be discounted. Medications may be adjusted for statistically, but effects on sleep architecture may go beyond conventional metrics. Thus, the deck may be stacked against a single-night PSG to provide strong individual-level predictive value. 

The accessibility and cost-effectiveness of PSGs also call into question the role of sleep markers as predictive tools. While cost and access vary by location, a single night of PSG can range anywhere from hundreds to thousands of dollars. To justify PSG as a predictive tool in clinical settings, prioritizing interpretability, replicability, and generalization is paramount. Additionally, the current model of comprehensive, full-body PSG creates barriers for multi-night and at-home recordings. Instead of a single night of multi-modal data acquisition, identification of a few key modalities (e.g., EEG, ECG) that can be used comfortably at home may enable patient-level sleep profiles that can track aggregate risk of cognitive impairment and help distinguish between signs of disease and a single night of poor sleep.

The results of this challenge reveal several key design and input elements that contribute to higher AC-AUROC for this task. The impact of representation learning, broad multi-modal input, fusion modeling, classical ML, and sequential learning may help guide future iterations of cognitive impairment prediction models that incorporate multiple nights of recordings per patient.

\section*{Conclusion}

The George B. Moody PhysioNet Challenge 2026 was an open challenge that asked participating teams to predict cognitive impairment (MCI, AD, dementia) using polysomnography. Each team's final model was tested on sleep data from a held-out institution and evaluated using an age-conditioned AUROC metric. In this meta-analysis, we selected 41 teams to characterize and compare. A 26-element rubric was designed to capture the broad design decisions made by each team, spanning model architectures, training objectives, signal inputs, annotated inputs, and demographics. We used this rubric and a hand-crafted architectural taxonomy to identify the design elements that were most associated with AC-AUROC. We found that teams who combined classical machine learning and neural network paradigms, but did not make use of a pretrained foundation model, held a significantly higher average AC-AUROC. 

Custom representation learning was the strongest positive individual association with AC-AUROC. Though exploratory, this finding, combined with the non-association of foundation model use with performance, suggests that the non-task-specific nature of foundation models may not allow for the disease-specific encoding needed to accurately predict MCI, AD, or dementia. EOG as an input was found to be significantly negatively associated with performance, but this finding may be interpreted as a penalty on broad multi-modal input without a model architecture or training scheme that combines different signals. As standalone features, foundation model use, transformer networks, decision tree classifiers, classical machine learning, sequential learning, CAISR annotations/sleep staging, ECG inputs, and respiratory event annotations all did not have any independent effect on performance. However, when testing for interaction terms, fusion modeling combined with ECG or EMG, as well as classical ML combined with ECG, EMG, or EOG, were all found to be interaction pairs that were associated with statistically higher performance, supporting the finding that using multiple modalities is best when using a mix of architectures. 

A separate analysis of the library calls associated with AC-AUROC separately partitioned teams that developed their own PyTorch models, supporting that this is associated with higher performance. We reflect on the impact of this work regarding foundation model use, after finding no such association between general sleep or time-series representations and AC-AUROC. Finally, the results of this challenge demonstrate that a single night of PSG contains enough dysfunction-specific signal to provide evidence for further investigation between sleep and neurodegeneration, but that more work is needed before this mechanism can become a reliable form of prediction.

\section*{Supporting information}

\paragraph*{S1 Appendix.}
\label{S1_Appendix}
\textbf{Description of rubric elements.} 

The rubric describes what each team's final model pipeline contains. Each team received a \textbf{True} or \textbf{False} indicator on 26 elements, originally scored by Claude Opus 5 \cite{Anthropic2026Claude}, and manually checked by a human reviewer. An element counts only if it is reachable from the submission's training and inference entry points and affects the model. This criterion excludes commented or never-called functions, experiments and alternative files, code disabled by a configuration setting, and features computed but removed. Some elements are subsets of others, overlapping by design (e.g., all models with Decision Tree Classifiers \textbf{True} will also have  Classical ML Pipeline \textbf{True}). Below are the in-depth descriptions of all 26 rubric elements.

\begin{enumerate}
    \item \textbf{Classical ML Pipeline.} A non-neural machine learning model, such as logistic regression, a support vector machine, linear discriminant analysis, or a tree ensemble, is part of the final pipeline. This includes any fitted classical model that affects the prediction counts, including one that produces a feature or adjusts the output rather than making the final prediction.
    \item \textbf{Decision Tree Classifier.} A tree-based classifier, such as a Random Forest or gradient boosting (XGBoost, LightGBM, CatBoost, histogram gradient boosting, Extra Trees), contributes to the prediction. The tree model does not have to be the only classifier or the one producing the final number. A tree-based classifier in a single branch of an ensemble model is enough (2828). Tree-based ranking models also count (2609, 2813, 2163). This element is nested within element 1.
    \item \textbf{Neural Network Pipeline.} A neural network of any kind is used in the final pipeline. This includes networks trained by the team, frozen pretrained networks used as feature extractors, and networks that only produce an intermediate output. Despite being a frozen neural network, usage of CAISR-generated annotations does not count.
    \item \textbf{Transformer Network.} The final pipeline contains a transformer, meaning self-attention or similar attention-based layers. This includes frozen pretrained models and hybrids. This element is nested within element 3.
    \item \textbf{Convolutional Network.} The final pipeline contains convolutional layers. This includes frozen pretrained models and convolutional front ends of larger networks, such as the tokenizer layers in SleepFM (2505, 2687). This element is nested within element 3.
    \item \textbf{Recurrent Network.} The final pipeline contains a recurrent layer, such as an LSTM or GRU. Recurrent members of an ensemble and frozen recurrent networks producing features count. This element is nested within element 3.
    \item \textbf{Foundation Model Derivative.} The team fine-tuned, or added a classifier to, an existing foundation model. This broadly defines use of models that are loaded with pretrained weights as part of the final pipeline. The complete list of foundation models used was: SleepFM (2505, 2687), Philosopher's Stone (2533, 2768), Hypnos (2394), MOMENT (2813), LPSGM (2780), TabPFN (2591, 2828), TabFM (2387), and PROPHECG (2652).
    \item \textbf{Fusion Modeling.} The pipeline combines more than one paradigm among Classical ML, Neural Network, and Foundation Model. Blending predictions, for example, averaging a tree ensemble's output with a neural network's output (2346, 2361, 2609, 2828) counts. Feeding one paradigm into another, for example, foundation-model embeddings feeding XGBoost (2768, 2780) also count. Blending several algorithms within the same paradigm does not count.
    \item \textbf{Representation Learning.} The team's own pipeline includes a distinct training objective for learning a representation of the data \textit{before} downstream classification. Using a pretrained encoder does not count as learning a representation. Even if a model blends modalities or signals to learn internal features, a network trained only on the classification label does not count.
    \item \textbf{Feature Extraction.} The team computes its own features from the physiological signals and uses them in the pipeline, such as band power, heart rate variability, spindle density, or coherence. The features must be computed from a physiological signal, and this element is independent of CAISR annotations. Preprocessing that a pretrained foundation model requires does not count (2768, 2505).
    \item \textbf{Sequential Learning.} A model learns patterns over time by windowing the inputs while keeping their temporal order. Only models where the time-ordered data reaches the model count. Computing features by epoch or part of the night and then reducing them to one fixed vector before input into the model does not count (2106, 2387, 2428, 2652, 2828). Multiple-instance models that treat windows as an unordered set do not count (2361, 2394, 2441, 2609, 2855).
    \item \textbf{EEG Inputs.} Use of brain-activity signals, or features computed from them. The number of channels used is not recorded. Use of CAISR outputs does not count as signal use.
    \item \textbf{ECG Inputs.} Use of heart-activity signals, or features computed from them such as heart rate variability. Use of CAISR outputs does not count as signal use.
    \item \textbf{EOG Inputs.} Use of eye-movement signals, or features computed from them. Use of CAISR outputs does not count as signal use.
    \item \textbf{EMG Inputs.} Use of muscle-activity signals from the chin, arms, or legs, or features computed from them. Use of CAISR outputs does not count as signal use.
    \item \textbf{Respiration Inputs.} Use of chest or abdominal respiratory effort sensors, or features computed from them. Lower-priority use where respiration inputs are only used if airflow channels are not found (2083, 2110, 2591, 2780) counts. Use of CAISR outputs does not count as signal use.
    \item \textbf{Airflow Inputs.} Use of thermal or pressure airflow sensors, or features computed from them. PAP (positive airway pressure) flow and pressure channels also count. Lower-priority use (2079, 2441, 2753) counts. Use of CAISR outputs does not count as signal use.
    \item \textbf{Human Annotations.} Use of annotations scored by trained sleep technicians. Use of human annotations for training only (2692) or as fallbacks if CAISR annotations are not available (2079, 2771) counts.
    \item \textbf{CAISR Annotations.} Use of the provided CAISR annotations. This element scored identically to Sleep Staging Inputs across all teams, so the two were merged into one feature in the performance analyses. Because the rubric is intended to describe any team submission, and it is possible to use some of the CAISR annotations without including sleep stages, these elements are described separately in the rubric.
    \item \textbf{Sleep Staging Inputs.} Use of human or CAISR sleep stage annotations. This includes stage summaries as features and stages used to mask signals, for example, computing band power separately in REM sleep.
    \item \textbf{Arousal Inputs.} Use of human or CAISR arousal annotations, marking brief increases in EEG frequency during sleep.
    \item \textbf{Respiratory Event Inputs.} Use of human or CAISR event annotations such as apneas or hypopneas. An aggregated apnea-like index derived directly from the respiration signal does not count (2079).
    \item \textbf{Limb Movement Inputs.} Use of human or CAISR limb movement annotations, such as periodic limb movements. Leg EMG used directly does not count as a limb movement annotation.
    \item \textbf{Demographic Inputs.} Use of patient demographics, such as age, sex, race, ethnicity, or BMI, as model inputs. Any one field is enough, and the element does not record which fields were used.
    \item \textbf{Age Inputs.} Use of age specifically as a model input. In the 41 teams tested, this element scored identically to the Demographic Inputs element, meaning no teams excluded age while using other demographic inputs such as sex.
    \item \textbf{Age-Confound Handling.} The pipeline explicitly accounts for age in how it is trained or makes predictions, beyond simply using age as an input. Age-specific decision thresholds or prevalence calibration, using age-subtracted feature residuals, age-matched or age-grouped training, and age-targeted training losses all count. Using AC-AUROC as a metric for validation, early stopping, or model selection does not count. Features that are described as age-independent without being computed from age also do not count. 
\end{enumerate}

\paragraph{S2 Table.}
\label{S2_Table}
\textbf{Team Performances and Classifications.}

\begin{table}[htbp]
  \centering
  \small
  \caption{\textbf{Team Performances and Classifications.} Standard and age-conditioned AUROC for included teams in the 2026 PhysioNet Challenge meta-analysis, sorted by team ID. Citations are listed for teams that submitted short papers explaining their solutions.}
  \label{tab:team-auroc}
  \begin{tabularx}{0.95\textwidth}{>{\raggedright\arraybackslash}Xcccccc}
    \toprule
    Team Name & Team ID & \begin{tabular}[b]{@{}c@{}}Age-conditioned\\AUROC\end{tabular} & \begin{tabular}[b]{@{}c@{}}Standard\\AUROC\end{tabular} & \begin{tabular}[b]{@{}c@{}}Taxonomy\\Branch\end{tabular} & \begin{tabular}[b]{@{}c@{}}Rubric\\Cluster\end{tabular} & \begin{tabular}[b]{@{}c@{}}Library\\Cluster\end{tabular} \\
    \midrule
    POLSL & 2079 & 0.593 & 0.778 & A & J6 & C5 \\
    labnofer & 2083 & 0.583 & 0.751 & A & J6 & C1 \\
    CLJ Ulm & 2106 & 0.615 & 0.815 & A & J6 & C5 \\
    HJKL-IoMT-2026 & 2110 & 0.577 & 0.757 & A & J6 & C5 \\
    CLECLINIC~\cite{Saini2026_116} & 2130 & 0.708 & 0.746 & C & J5 & C4 \\
    Team Narnia & 2156 & 0.600 & 0.811 & A & J6 & C5 \\
    gdub~\cite{Kapavarapu2026_566} & 2163 & 0.610 & 0.768 & A & J6 & C5 \\
    TLAN\_ULM & 2211 & 0.611 & 0.795 & A & J6 & C5 \\
    TemporalSync & 2212 & 0.633 & 0.785 & A & J6 & C3 \\
    Nueroysys26-TD & 2295 & 0.645 & 0.807 & A & J6 & C5 \\
    Ex juvantibus & 2300 & 0.630 & 0.814 & A & J4 & C5 \\
    AP Lab & 2346 & 0.709 & 0.810 & C & J5 & C4 \\
    SwatBeat~\cite{Moser2026_245} & 2347 & 0.587 & 0.806 & A & J6 & - \\
    NLICA~\cite{Cha2026_593} & 2361 & 0.703 & 0.787 & C & J5 & C4 \\
    bashlab~\cite{Shouborno2026_565} & 2387 & 0.678 & 0.822 & D & J5 & C5 \\
    Headington Dreamers & 2394 & 0.693 & 0.767 & E & J7 & C4 \\
    ISIBrno-AIMT~\cite{Nejedly2026_203} & 2410 & 0.623 & 0.760 & C & J1 & C4 \\
    unchartered iitian & 2428 & 0.597 & 0.767 & A & J6 & C5 \\
    NETMIT & 2441 & 0.745 & 0.815 & B & J8 & C4 \\
    BetterPSG~\cite{Zhou2026_113} & 2505 & 0.620 & 0.779 & D & J5 & C5 \\
    HEAT\_ETRI & 2514 & 0.669 & 0.774 & A & J6 & C5 \\
    BioAI-UDFJC & 2533 & 0.639 & 0.816 & D & J5 & C5 \\
    Pulse Saver & 2591 & 0.546 & 0.769 & E & J5 & C5 \\
    NeuroUC3M~\cite{MunozPerez2026_480} & 2609 & 0.749 & 0.827 & C & J6 & C4 \\
    Koalalition~\cite{Fischer2026_194} & 2626 & 0.683 & 0.814 & A & J6 & C5 \\
    REMedy~\cite{Cajal2026_262} & 2652 & 0.681 & 0.831 & D & J3 & C3 \\
    Everybody Hearts (REM)~\cite{Wang2026_178} & 2687 & 0.594 & 0.784 & E & J5 & C4 \\
    Matcha~\cite{Bao2026_79} & 2692 & 0.727 & 0.773 & C & J5 & C4 \\
    OOM\_finder~\cite{Ehrlich2026_384} & 2715 & 0.624 & 0.802 & A & J6 & C5 \\
    CapyBraina & 2748 & 0.622 & 0.775 & A & J6 & C5 \\
    Amrita Singh~\cite{Jha2026_476} & 2753 & 0.626 & 0.752 & A & J6 & C5 \\
    yash\_onward\_IITR & 2764 & 0.686 & 0.833 & A & J6 & C5 \\
    Better Call Sandman~\cite{Niemi2026_87} & 2765 & 0.703 & 0.829 & A & J6 & C2 \\
    SleepLens & 2768 & 0.569 & 0.764 & D & J5 & C5 \\
    Biosignal Pilots~\cite{Hohmuth2026_365} & 2771 & 0.671 & 0.797 & C & J6 & C3 \\
    CCA\_BH & 2780 & 0.715 & 0.815 & D & J5 & C4 \\
    SECVC~\cite{Bohus2026_454} & 2813 & 0.604 & 0.751 & D & J5 & C5 \\
    NeuroAI~\cite{Behboudi2026_461} & 2828 & 0.704 & 0.820 & D & J5 & C5 \\
    CAU\_KU~\cite{Lee2026_71} & 2855 & 0.705 & 0.792 & B & J2 & C4 \\
    NUS Sleepy Scientists & 2858 & 0.654 & 0.785 & A & J6 & C5 \\
    MiCOR-PSG & 2885 & 0.501 & 0.763 & B & J1 & C4 \\
    \bottomrule
  \end{tabularx}
\end{table}

\paragraph{S3 Appendix.}
\label{S3_Appendix}
\textbf{Team Codebase Summaries.}

Brief descriptions of the 41 teams in the analysis in ascending order are shown below. Each one describes the shipped pipeline only. Code that was tested but abandoned or switched off is not described unless needed to avoid misinterpretation.

\begin{itemize}
    \item \textbf{2079 (POLSL):} A classical pipeline that classifies about 88 hand-crafted features with LightGBM: stage-conditioned EEG spectral, entropy and spindle/slow-wave measures, ECG heart-rate variability, a respiration-derived apnea proxy, CAISR sleep architecture and demographics. A demographics-only LightGBM (used when no PSG is available) is blended with the full-feature model, and an age-cohort-specific threshold sets the binary output.
    \item \textbf{2083 (labnofer):} A classical pipeline in which XGBoost classifies demographics, simple time-domain and Hjorth statistics from seven signal groups (EEG, EOG, EMG, ECG, respiration/airflow, SpO2) and CAISR-derived summary indices. It stays close to the official Challenge example code, so it contains very little team-written code.
    \item \textbf{2106 (CLJ Ulm):} A logistic regression, with recursive feature elimination, on a curated feature set dominated by CAISR-derived sleep, arousal, respiratory and limb-movement summaries and by ECG heart-rate variability and post-arousal heart-rate surges. EEG spectral features are computed but excluded from the model.
    \item \textbf{2110 (HJKL-IoMT-2026):} A single histogram gradient-boosting classifier on about 90 features: demographics, time-domain and spectral statistics from EEG, EOG, EMG, ECG and respiratory/airflow channels, and CAISR sleep architecture, event indices and stage-conditioned SpO2/airflow/EEG statistics.
    \item \textbf{2130 (CLECLINIC) \cite{Saini2026_116}:} A from-scratch InceptionTime-style 1D CNN, with a multi-head attention layer across feature families, reads an ordered sequence of up to 1,024 30-second epochs of hand-crafted EEG, EMG, ECG and SpO2 features with CAISR stage and event information, alongside static demographics. Two classical models are built in: a ridge-regression brain-age gap feeds the network as a feature, and a logistic-regression age-aware calibrator adjusts its output; training uses an age-conditioned weighted loss.
    \item \textbf{2156 (Team Narnia):} A calibrated logistic regression on 48 features: demographics, CAISR sleep-architecture and event-rate summaries, and Hjorth ratios computed from EEG and chin EMG within CAISR-defined sleep stages. Two features are residualized against age, and the probability is thresholded at a tuned 0.10.
    \item \textbf{2163 (gdub) \cite{Kapavarapu2026_566}:} An ensemble of Extra Trees, CatBoost and LightGBM on a large feature set covering demographics, summary statistics from every PSG channel, CAISR annotations and EEG microstructure, with cross-site feature filtering and isotonic calibration. The final score blends this calibrated probability with a LightGBM ranker trained within narrow age bins, and the binary output uses age-specific prevalence thresholds.
    \item \textbf{2211 (TLAN\_ULM):} XGBoost on a compact 17-feature vector: age, CAISR-derived sleep, arousal and limb-movement measures, and stage-gated features from EEG, chin EMG, ECG and SpO2 (spindles, REM theta/alpha ratio, heart-rate variability, hypoxic burden). The model uses fixed hyperparameters and a custom probability threshold of 0.149.
    \item \textbf{2212 (TemporalSync):} A stacking ensemble (LightGBM, XGBoost, random forest, and CatBoost, with a logistic-regression meta-model) on demographics and about 60 sleep-architecture and fragmentation features derived only from CAISR annotations.
    \item \textbf{2295 (Nueroysys26-TD):} A single histogram gradient-boosting classifier on EEG spectral, oximetry, respiratory-rate and CAISR-derived features plus sex, after site-wise quantile normalization. A ridge-regression ``brain-age index'' residual is added as a feature, and features are screened by leave-one-site-out logistic regression before training.
    \item \textbf{2300 (Ex juvantibus):} A deliberately minimal model: an L2 logistic regression trained as a pairwise ranker on case–control pairs matched within two years of age. It uses only age and two CAISR-derived features (late-night REM fraction and the variability of the N2 probability trace), with no raw signals.
    \item \textbf{2346 (AP Lab):} A rank blend of three paradigms: LightGBM on about 110 hand-crafted features (demographics, CAISR-derived stage-transition, respiratory, arousal and limb features, heart-rate variability, EEG), a transformer/GRU ensemble over the ordered per-epoch feature sequence, and a 1D CNN on raw EEG windows.
    \item \textbf{2347 (SwatBeat) \cite{Moser2026_245}:} A MATLAB pipeline that trains a linear support vector machine, with a 12:1 cost on false negatives, on 9 hand-picked features out of about 98 computed: age, EEG theta measures, an EOG saccade-velocity index, a leg-EMG spectral ratio, ECG RR interval, SpO2 time below 90\%, and CAISR limb-movement and wake-after-sleep-onset measures. It is the only non-Python submission, so it is excluded from the library-call (AST) analyses.
    \item \textbf{2361 (NLICA) \cite{Cha2026_593}:} An equal-weight blend of a tree ensemble (random forest, Extra Trees and XGBoost over 10 seeds) on 281 hand-crafted EEG features plus CAISR and demographic features, and a from-scratch 1D CNN on raw 30-second EEG epochs pooled as an unordered bag. The hand-crafted features are residualized against age, and age-conditioned prevalence is used for thresholding.
    \item \textbf{2387 (bashlab) \cite{Shouborno2026_565}:} A rank-averaged blend of LightGBM and the pretrained TabFM tabular foundation model (weighted 0.7 toward TabFM) on about 150 features: demographics, CAISR summaries, ECG heart-rate variability, EEG spectral and complexity measures, and SpO2 desaturation. At inference, both models are re-fitted on training features re-colored (CORAL) to match the test site, and the binary decision uses age-conditioned prevalence.
    \item \textbf{2394 (Headington Dreamers):} A frozen sleep foundation model (Hypnos) embeds central EEG (C3/C4) for each 30-second epoch, and these embeddings, joined with a CAISR sleep-stage indicator, feed a gated-attention multiple-instance classifier trained from scratch (five cross-validation models averaged). No hand-crafted features, other signals, or demographics are used.
    \item \textbf{2410 (ISIBrno-AIMT) \cite{Nejedly2026_203}:} A two-stage design in which the team's own pretrained transformer generates a hypnogram from EEG (with EOG, EMG and ECG side channels), making it the only team that generates its own sleep staging rather than taking it from CAISR or human scoring. That hypnogram conditions 22 hand-crafted EEG features plus mean SpO2, and a random forest on these features and age makes the prediction.
    \item \textbf{2428 (unchartered iitian):} A weighted blend of two LightGBM models, a histogram gradient-boosting model and a logistic regression (35/35/15/15) on an extensive hand-crafted feature set: CAISR sleep architecture, events and hypnogram dynamics; EEG, ECG, SpO2, EOG, EMG and respiratory-effort features; age-band z-scored and interaction terms; and demographics. Training adds site-balancing weights, Platt calibration, a learned age-residualization term and a reward-optimized threshold.
    \item \textbf{2441 (NETMIT):} Two frozen encoders that the team pretrained itself, an attention-based (Perceiver-style) encoder on EEG multitaper spectrograms and a breathing encoder on chest/abdominal effort (with airflow as a fallback), produce pooled embeddings for a small MLP head trained from scratch (three folds averaged). No demographics or annotations are used.
    \item \textbf{2505 (BetterPSG) \cite{Zhou2026_113}:} The submission ships pre-fitted models rather than training at submission time. Four branches are scored: a logistic regression on frozen SleepFM EEG embeddings, a logistic regression on CAISR stage statistics, XGBoost on CAISR sleep architecture, and histogram gradient boosting on age, sex and BMI. Their outputs are combined by two meta-models (an XGBoost stacker weighted by site, age and class, and an age-matched pairwise logistic regression) whose outputs are averaged.
    \item \textbf{2514 (HEAT\_ETRI):} A calibrated random forest on 39 features: age and BMI, five CAISR sleep statistics, EEG spectral and complexity features from the first NREM period, and spindle and slow-wave morphology. Training augments the data by simulating missing frontal EEG, and the binary output uses age-specific prevalence thresholds.
    \item \textbf{2533 (BioAI-UDFJC):} A fixed-weight ensemble of six logistic regressions built on three inputs: CAISR features plus age; the outputs of the frozen Philosopher's Stone foundation model applied to one central EEG channel (four cognitive scores and a PCA-compressed embedding); and sleep-fragmentation and respiration/SpO2 features. The components are combined with fixed 0.75/0.15/0.10 weights.
    \item \textbf{2591 (Pulse Saver):} A pretrained tabular foundation model (TabPFN) classifies hand-crafted features: demographics, time-domain and Hjorth statistics from seven signal groups, and CAISR-derived features, all z-scored per recording site to counter site leakage. A LightGBM alternative remains in the code but is switched off.
    \item \textbf{2609 (NeuroUC3M) \cite{MunozPerez2026_480}:} A pipeline designed for cross-site generalization that rank-blends two paradigms: a feature model (logistic regression, histogram gradient boosting and an age-grouped ranker) on about 1,000 gain-invariant features from EEG, ECG, chin EMG, SpO2 and CAISR annotations with heavy per-site normalization, and a small 1D CNN on raw EEG pretrained with a contrastive self-supervised objective. CAISR arousal and limb features are computed but excluded as site-specific hazards.
    \item \textbf{2626 (Koalalition) \cite{Fischer2026_194}:} A bagged ensemble of 15 XGBoost models on about 100 features: stage-specific EEG band power, spindles, slow waves and their coupling, heart-rate variability, CAISR respiratory events, SpO2, sleep architecture and a chin-EMG atonia proxy. Every feature also gets an age-residualized copy.
    \item \textbf{2652 (REMedy) \cite{Cajal2026_262}:} A model with no CAISR or human annotations (one of five such teams): windowed features from EEG, ECG (including an ``ECG age'' from the frozen PROPHECG network) and respiratory effort, airflow and SpO2 are summarized per patient and combined with age and sex. One XGBoost model is trained for each combination of available signal types, and inference routes each patient to the model matching their signals.
    \item \textbf{2687 (Everybody Hearts (REM)) \cite{Wang2026_178}:} A frozen SleepFM foundation model encodes 5-minute chunks of multimodal PSG (EEG/EOG, ECG, EMG, and respiratory signals), and a bidirectional LSTM with attention pooling, informed by CAISR stage and event features, combines them across the night. The result is joined with demographic and CAISR-summary embeddings, and training uses several domain-generalization losses, with five cross-validation models averaged at inference.
    \item \textbf{2692 (Matcha) \cite{Bao2026_79}:} A self-supervised multimodal PSG encoder that the team trained itself (per-signal convolutional stems and transformers, with auxiliary sleep-stage and event heads supervised by human and CAISR annotations) feeds a full-night transformer, ensembled over three seeds. Its output is adjusted by linear corrections fitted on CAISR summary features and a site-specific follow-up-horizon term.
    \item \textbf{2715 (OOM\_finder) \cite{Ehrlich2026_384}:} An elastic-net logistic regression on demographics and 36 summary features derived from CAISR annotations. Code for raw-signal and human-annotation features exists but is commented out, so no raw signal reaches the model.
    \item \textbf{2748 (CapyBraina):} A shrinkage linear discriminant analysis on 73 features (a subset chosen offline) from demographics and CAISR-derived sleep, event, and interaction features, deliberately avoiding raw signals because of cross-site shift. A boosting model is also fitted but receives zero weight.
    \item \textbf{2753 (Amrita Singh) \cite{Jha2026_476}:} Two parallel heads, each blending logistic regression and histogram gradient boosting, on a wide feature set (EEG, ECG, SpO2, EOG, EMG and respiration features, CAISR architecture and events, demographics). An age-residualized head produces the ranking score, a calibrated head with an age-local prevalence prior produces the binary decision, and the threshold is chosen by a leave-one-site-out sweep that falls back to predicting all negatives.
    \item \textbf{2764 (yash\_onward\_IITR):} A single 15-feature logistic regression: age, sex and 11 CAISR clinical summaries, plus two composite scores. One composite is an unsupervised EEG ``dedifferentiation'' index, and the other is the risk score of a published Cox dementia model reconstructed from EEG; both are standardized within the site being scored without using labels.
    \item \textbf{2765 (Better Call Sandman) \cite{Niemi2026_87}:} An XGBoost pipeline with a correlation filter, grid-searched using an AC-AUROC criterion, on demographics, stage-specific EEG spectral features, ECG heart-rate variability, SpO2 desaturation, and CAISR summaries. It is a singleton in the library-call tree because it uses libraries no other team uses.
    \item \textbf{2768 (SleepLens):} The frozen Philosopher's Stone foundation model, applied to one central EEG channel with age and sex, yields four cognition scores and a 1024-dimensional embedding. These are joined with demographics and 35 CAISR-derived features, and two XGBoost models (one on all features, one on a 20-feature subset) are averaged.
    \item \textbf{2771 (Biosignal Pilots) \cite{Hohmuth2026_365}:} A tabular pipeline on EEG band-power, spindle, slow-oscillation and coupling features, ECG heart-rate variability, CAISR annotations (with human annotations as a fallback) and demographics, plus cyclic-alternating-pattern features from a pretrained LSTM. The classifier (XGBoost, LightGBM, random forest, or a voting/stacking ensemble) is chosen on a holdout set and trained with age-band sample weights.
    \item \textbf{2780 (CCA\_BH):} XGBoost on a fused feature vector: hand-crafted features from EEG, EOG, EMG, ECG and respiratory/airflow channels, CAISR summaries, demographics, embeddings from the frozen LPSGM foundation model run over 20-epoch sequences, and embeddings from a GRU spectrogram autoencoder that the team trained. It uses a single global threshold.
    \item \textbf{2813 (SECVC) \cite{Bohus2026_454}:} A model that uses only CAISR annotations and demographics, with no raw signals: a night-long sequence of CAISR stage probabilities and event densities is embedded by the frozen MOMENT foundation model, and hand-crafted CAISR features form a second view. Each view drives an age-matched pairwise gradient-boosting ranker, and the averaged ranking score is combined with a logistic-regression demographic prior.
    \item \textbf{2828 (NeuroAI) \cite{Behboudi2026_461}:} A blend centred on the pretrained TabPFN tabular foundation model (75\%) and LightGBM (25\%) over a rich hand-crafted feature set (EEG, ECG, chin EMG, respiratory effort, airflow, SpO2 and CAISR dynamics, with age and sex). This is further combined with a TabPFN branch on lateral EEG features and logistic-regression branches, including CAISR models trained on within-site age-matched pairs.
    \item \textbf{2855 (CAU\_KU) \cite{Lee2026_71}:} Two from-scratch CNNs on six EEG derivations, a 1D CNN on raw 30-second windows and a 2D CNN on log-power spectrograms, whose window-level outputs are pooled per patient and averaged. No other signal, annotation, or demographic input is used, and age only sets the decision thresholds.
    \item \textbf{2858 (NUS Sleepy Scientists):} XGBoost on 67 features: demographics, 12 CAISR summary statistics and 45 stage-specific EEG band-power features from six derivations.
    \item \textbf{2885 (MiCOR-PSG):} An end-to-end deep model trained on raw PSG with no hand-crafted features or annotations: 1D-CNN embeddings of 5-second segments from four channel groups pass through two transformers (within segment and across 10-minute blocks) and attention-based pooling over blocks, then join a demographics embedding. A complete random-forest pipeline also exists in the repository but is not used by the model inference points.
\end{itemize}

\section*{Acknowledgments}

This research was supported by the National Heart, Lung, and Blood Institute (NHLBI: R01HL161253); the National Institute of Biomedical Imaging and Bioengineering (NIBIB: R01EB030362); the National Center for Advancing Translational Sciences of the National Institutes of Health (NCATS: UL1TR002378) and AliveCor (through an unrestricted gift). XV acknowledges partial support through unrestricted funds from ARCS Foundation. The content of this manuscript is solely the responsibility of the authors and does not necessarily represent the official views of the above entities.

\nolinenumbers

%
%

\bibliography{references.bib,challenge2026_cinc_paper.bib}

\end{document}